\documentclass[aps,prb,reprint,a4paper,amsmath,amssymb,superscriptaddress]{revtex4-2}
\usepackage{graphicx}
\usepackage{booktabs}
\usepackage[hidelinks]{hyperref}

\usepackage{xcolor} 
\begin{document}
	\title{Nonlinear Optical Hallmarks of Layer-Stacking in MoS$_2$ Bilayers}

	\author{Aatif Ahmad}
	\affiliation{Department of Physics and Center for Theoretical Physics, National Taiwan University, Taipei 10617, Taiwan}

	\author{Guang-Yu Guo}
	\email{gyguo@phys.ntu.edu.tw}
	\affiliation{Department of Physics and Center for Theoretical Physics, National Taiwan University, Taipei 10617, Taiwan}
	\affiliation{Physics Division, National Center for Theoretical Sciences, Taipei 10617, Taiwan}

	\begin{abstract}
		Bilayer MoS$_2$ has several stacking orders with different symmetries. Besides the common 2H and 3R bilayers, AA bilayers with the second layer exactly on top of the first have recently been grown by chemical vapor deposition. AA and 3R both lack inversion symmetry and give the same second harmonic generation (SHG) pattern at normal incidence. AA has therefore been identified by electron diffraction and microscopy. Second-order nonlinear optical responses offer a complementary probe since their selection rules are fixed by symmetry. Using \textit{ab initio} density functional theory and symmetry analysis, we investigate these responses for AA and 3R bilayers, and the monolayer. The horizontal mirror plane of AA forbids every second-order response with an out-of-plane component, in both SHG and the bulk photovoltaic effect. Normally incident light drives a vertical shift current only in 3R. Our \textit{ab initio} calculations reveal that at 532 nm its conductivity exceeds a model estimate by more than an order of magnitude and is of the same order as the measured device photoresponse. Obliquely incident circularly polarized light drives an in-plane injection current only in 3R. The in-plane SHG is large in both stackings, and its two-photon resonance matches experiment without energy shift. Interlayer coupling suppresses the in-plane shift current most in AA. At oblique incidence, the complex out-of-plane susceptibilities of 3R give unequal lobes, nonzero minima or both, depending on wavelength, whereas AA keeps six equal lobes with zeros. These on/off signatures give three nonlinear optical means that distinguish AA from 3R.
	\end{abstract}
	
	\maketitle
	\section{Introduction}\label{intro}
	In van der Waals bilayers, the relative stacking between the layers sets their point group symmetry, and symmetry decides which optical responses are allowed. In bilayer MoS$_2$, the 2H stacking restores inversion symmetry, which forbids every second-order response in the electric-dipole approximation. In contrast, the rhombohedral (3R) stacking keeps the layers parallel and polar such that the second harmonic generation (SHG) grows quadratically with layer number~\citep{Zhao2016}. This produces large nonlinear optical responses that have been used in compact frequency converters~\citep{Xu2022,Zograf2024}, and 3R-MoS$_2$ also shows a strain-enhanced bulk photovoltaic effect (BPVE)~\citep{Dong2023} and a polarization-driven photovoltaic effect in graphene-contacted devices~\citep{Yang2022}.
	
	Recently,~\citet{Yang2026} used chemical vapor deposition to grow AA bilayer MoS$_2$, in which the second layer sits exactly on top of the first. They found a direct band gap in angle-resolved photoemission spectroscopy (ARPES) and enhanced photoluminescence~\citep{Yang2026}. Since AA and 3R both have parallel layers and are non-centrosymmetric, their in-plane SHG tensors have the same form (Sec.~\ref{structure}), and normal-incidence SHG classifies a flake only as parallel (AA or 3R) or antiparallel (2H). Therefore, the AA phase was identified by electron diffraction and by scanning transmission electron microscopy, including cross-sectional imaging~\citep{Yang2026}. Since the AA bilayer is metastable with respect to 3R, an optical test that separates the two, including mixed domains, would be valuable for growth and devices.
	
	The key difference between the two stackings lies in a single symmetry element. AA belongs to the point group D$_{3h}$, which contains a horizontal mirror plane $\sigma_h(z\rightarrow-z)$, whereas 3R belongs to its index-2 subgroup C$_{3v}$, which lacks this mirror plane. Any second-order response with an odd number of out-of-plane ($z$) indices changes sign under $\sigma_h$ and must vanish in AA. Moreover,~\citet{AhnGuoNagaosa} showed that in non-centrosymmetric materials with time-reversal symmetry (non-magnetic), only linear shift and circular injection currents are allowed to be non-zero. Combined with the point groups of the two structures, this allows the circular injection current to be non-zero only in 3R (Sec.~\ref{structure}). Since the 2H bilayer (D$_{3d}$) is centrosymmetric, all of these responses vanish. Therefore, the second-order responses with an out-of-plane index in SHG and in the bulk photovoltaic effects act as on/off fingerprints set by symmetry, independent of how accurately their magnitudes are calculated. In few-layer 3R-MoS$_2$, out-of-plane SHG emission dipoles have already been detected with radially polarized excitation~\citep{Liu2025}.
	
	Parts of this problem have been studied \textit{ab initio}.~\citet{He2022} computed the SHG susceptibility of AA and 3R MoS$_2$ bilayers and showed that their SHG patterns differ at oblique incidence, and the SHG of bilayer MoS$_2$ has since been calculated along an interlayer sliding path~\citep{Chen2026} and analyzed with symmetry-based design rules~\citep{Patra2026}. For the BPVE, the in-plane shift current and the out-of-plane photoinduced polarization of the 3R bilayer have been calculated~\citep{Xiao2022-3R-BPVE}, and its shift currents have been studied under a gate field~\citep{InacioBPVE2026}. The shift current of the AA bilayer has been calculated with density functional theory (DFT) and with a fitted tight-binding model~\citep{Bagaglini2026}, and the shift and injection currents have been computed for sliding MoSe$_2$~\citep{RoyMoSe2}. To our knowledge, the circular injection current of the 3R MoS$_2$ bilayer has not been reported, and no calculated vertical shift current has been compared with the vertical photocurrent measured in 3R devices~\citep{Yang2022}.
	
	Using DFT with Wannier interpolation at the interlayer distances in the grown bilayers~\citep{Yang2026}, we compute the shift current, the circular injection current and the SHG susceptibility of AA and 3R bilayer MoS$_2$ and of the monolayer (ML), and compare them with experiments. Here we present three salient findings. First, a vertical shift current and a circular injection current exist only in 3R. At normal incidence the vertical current does not depend on the linear polarization, consistent with the photocurrent measured in graphene-contacted 3R devices~\citep{Yang2022}, and at $532$ nm its conductivity is more than an order of magnitude above the model estimate used there. Second, the in-plane SHG is large in both stackings and its two-photon C resonance agrees with experiment without a scissors correction, while at oblique incidence the complex phase of the out-of-plane susceptibilities lifts the zeros of the 3R pattern. Third, interlayer coupling reduces the in-plane responses, most strongly the in-plane shift current of AA.
	
	\section{Theory and computational methods}\label{theory}
	\subsection{Crystal structure and symmetry}\label{structure}
\begin{figure}
		\centering
		\includegraphics[width=\columnwidth]{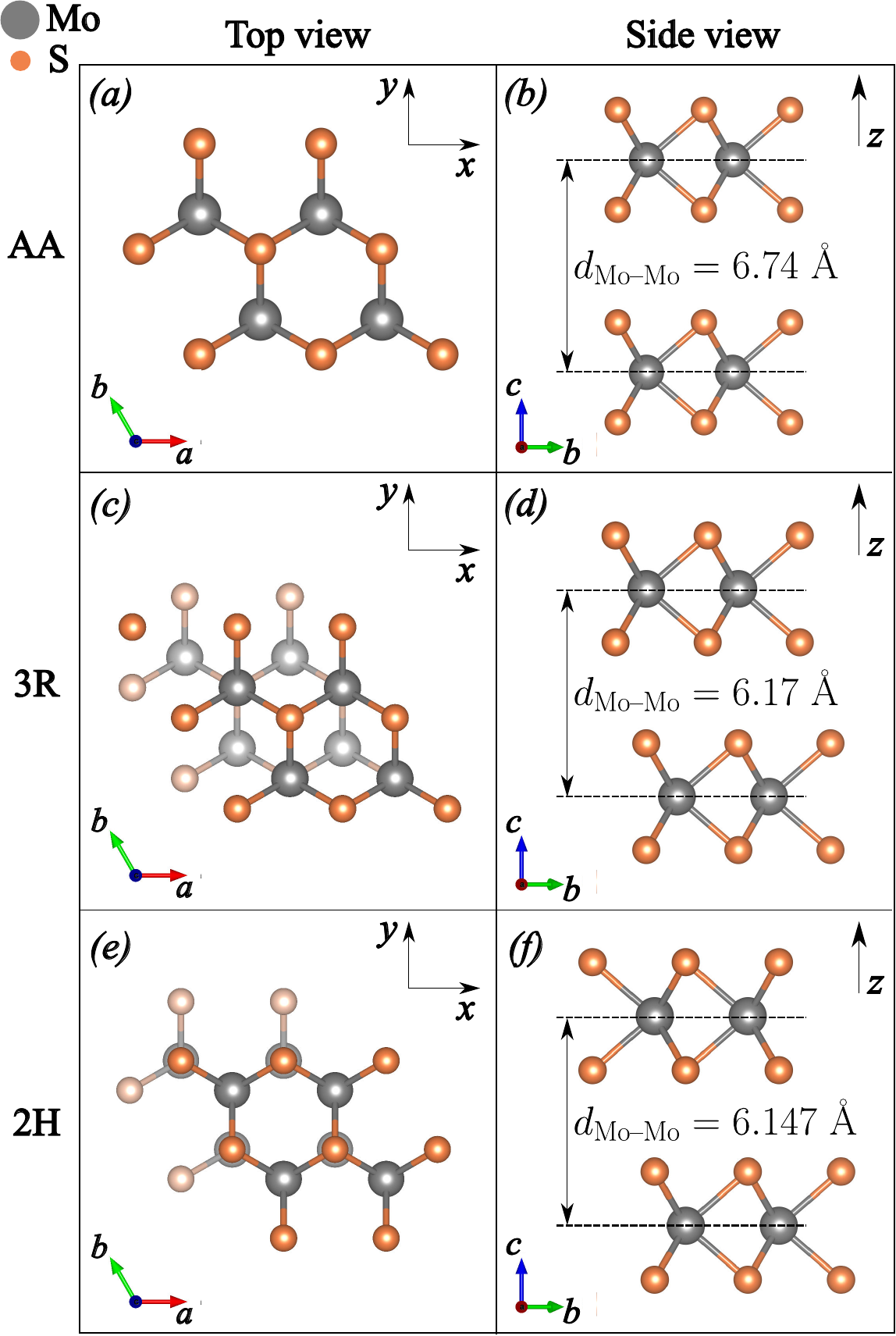}
		\caption{Crystal structures of the AA, 3R and 2H MoS$_2$ bilayers. (a, c, e) Top views along [0001]. (b, d, f) Side views along [2$\bar{1}\bar{1}$0], i.e., along the zigzag $(x)$ axis. The Mo--Mo interlayer distances $d_{\text{Mo--Mo}}$ are the experimental values for AA and 3R~\citep{Yang2026} and half the $c$ lattice constant of bulk 2H-MoS$_2$ for 2H~\citep{THBoker2001}.\label{fig:structure}}
	\end{figure}

	The crystal structures of the MoS$_2$ bilayers considered here are illustrated in Fig.~\ref{fig:structure}. We modeled the bilayers with the bulk experimental in-plane lattice constant of $a = 3.16$~\AA{}~\citep{THBoker2001}, with an intralayer sulfur-sulfur separation of $2z = 3.172$~\AA{} as in \citet{Wang&Guo}. The separations between the two Mo planes, $d\equiv d_{\mathrm{Mo\text{--}Mo}}$, are taken from experiment~\citep{Yang2026}, $d=6.74$~\AA{} (AA) and 6.17~\AA{} (3R). Our PBE-D3 energy minima, 6.78~\AA{} and 6.21~\AA{} respectively, lie within the experimental error bars of $\pm0.10$ and $\pm0.14$~\AA{}~\citep{Yang2026} (Fig. S1 in the Supplementary Material). A vacuum region of 20~\AA{} between the outermost S planes separates each bilayer from its periodic images along $z$. In the AA configuration, the second layer is stacked directly on top of the first, giving space group P$\bar{6}$m2 (No. 187) with the point group $\bar6$m2 (D$_{3h}$). In contrast, in the 3R configuration, the second layer is shifted laterally such that its molybdenum (Mo) atoms sit on top of the sulfur (S) atoms of the layer below, giving space group P3m1 (No. 156) with point group 3m (C$_{3v}$). In the 2H configuration, the second layer is rotated by 180$^\circ$ with respect to the first, which restores inversion symmetry (space group P$\bar{3}$m1, No. 164, point group $\bar{3}$m, D$_{3d}$)~\citep{MTENSOR}. We do not compute the 2H bilayer, since all the responses studied here vanish in it. We take $x$ along the zigzag direction, $y$ along armchair and $z$ out of plane.
	
	The SHG susceptibility of a material is a third-rank tensor $(\chi_{abc}^{(2)}:a,b,c=x,y,z)$ with 27 elements. However, in D$_{3h}$, with $x$ along the zigzag direction, only one independent element survives, $\chi^{(2)}_{xxy}=\chi^{(2)}_{xyx}=\chi^{(2)}_{yxx}=-\chi^{(2)}_{yyy}$. C$_{3v}$ lacks $\sigma_h$ of D$_{3h}$ and allows three more independent elements, $\chi^{(2)}_{xxz}=\chi^{(2)}_{yyz}$, $\chi^{(2)}_{zxx}=\chi^{(2)}_{zyy}$ and $\chi^{(2)}_{zzz}$ \citep{MTENSOR,Patra2026}, four in total. The linear shift conductivity $\sigma^{abc}$, which is symmetric in \textit{b} and \textit{c}, has the same form as $\chi^{(2)}$. The circular injection tensor $\eta^{abc}$ is antisymmetric in its last two indices. The threefold rotation forbids all of its elements with three in-plane indices or with two $z$ indices, $\sigma_h$ forbids those with one $z$ index, and the vertical mirror plane forbids $\eta^{zxy}$. Circular injection is therefore absent in AA, while 3R keeps a single independent element, $\eta^{xxz}=-\eta^{xzx}=-\eta^{yzy}=\eta^{yyz}$~\citep{MTENSOR}. Table~\ref{table:symmetry} lists these elements and the experimental geometry needed to measure each.
	
	\begin{table*}
		\caption{Symmetry-allowed second-order response elements of the 2H (D$_{3d}$), AA (D$_{3h}$) and 3R (C$_{3v}$) MoS$_2$ bilayers with $x$ along zigzag, $y$ along armchair and $z$ out of plane. $\checkmark$: allowed; $\times$: forbidden by symmetry.}\label{table:symmetry}
		\renewcommand{\arraystretch}{1.2}
		\begin{tabular*}{\textwidth}{@{\extracolsep{\fill}}llcccl@{}}
			\hline\hline
			Response  &  Component(s) &  2H(D$_{3d}$)  &  AA(D$_{3h}$)  &  3R(C$_{3v}$)  &  Geometry needed\\
			\hline
			SHG, in-plane & $\chi^{(2)}_{xxy}=\chi^{(2)}_{xyx}=\chi^{(2)}_{yxx}=-\chi^{(2)}_{yyy}$ & $\times$ & $\checkmark$ & $\checkmark$ & normal incidence\\ \addlinespace[4pt]
			SHG, & $\chi^{(2)}_{xxz}=\chi^{(2)}_{yyz}$ & $\times$ & $\times$ & $\checkmark$ & oblique incidence,\\
			out-of-plane & $\chi^{(2)}_{zxx}=\chi^{(2)}_{zyy}$ & & & & p-polarized detection (pp, sp)\\
			& $\chi^{(2)}_{zzz}$ & & & & \\ \addlinespace[4pt]
			Shift current, & $\sigma^{xxy}=\sigma^{xyx}=\sigma^{yxx}=-\sigma^{yyy}$ & $\times$ & $\checkmark$ & $\checkmark$ & normal incidence, lateral contacts\\
			in-plane & & & & & \\ \addlinespace[4pt]
			Shift current, & $\sigma^{xxz}=\sigma^{yyz}$ & $\times$ & $\times$ & $\checkmark$ & $\sigma^{xxz}$ at oblique incidence, lateral contacts\\
			out-of-plane & $\sigma^{zxx}=\sigma^{zyy}$ & & & & $\sigma^{zxx}$ at normal incidence, vertical contacts\\
			& $\sigma^{zzz}$ & & & & $\sigma^{zzz}$ at oblique incidence, vertical contacts\\ \addlinespace[4pt]
			Circular & $\eta^{xxz}=-\eta^{xzx}=-\eta^{yzy}=\eta^{yyz}$ & $\times$ & $\times$ & $\checkmark$ & oblique incidence,\\
			injection & & & & & current $\perp$ plane of incidence\\ \addlinespace[4pt]
			\hline\hline
		\end{tabular*}
	\end{table*}
	
	\subsection{Computational details}\label{comp}
	We used DFT with the generalized gradient approximation of Perdew, Burke, and Ernzerhof (PBE)~\citep{GGA} and the projector augmented-wave method~\citep{PAW}  as implemented in the Vienna \textit{ab initio} simulation package (VASP)~\citep{VASP1,VASP2} with the D3 dispersion correction (zero damping)~\citep{IVDWD3}. Spin-orbit coupling (SOC) and a large 500 eV plane-wave energy cutoff were used throughout. The self-consistent electronic convergence criterion was set to 10$^{-8}$ eV, and a $\Gamma$-centered \textit{k}-mesh of $20\times20\times1$ was used for the Brillouin zone integration with Gaussian smearing of $0.01$ eV.
	
	Converged nonlinear optical responses require a large number of $k$ points, and we therefore calculated the optical responses by Wannier interpolation~\citep{IbanezSC,WanInterpolation} based on the WANNIER90 package~\citep{Wannier90}. Because the Mo-$d$ and S-$p$ bands form an isolated group, no disentanglement was needed. We constructed 22 (ML) and 44 (bilayer) spinor Wannier functions by projection onto the Mo-$d$ and S-$p$ orbitals on a $20\times20\times1$~\textit{k}-mesh, without maximal-localization iterations. For an isolated group, projected and maximally localized Wannier functions span the same subspace and have the same gauge-invariant spread $\Omega_I$~\citep{Marzari2012review,Marzari1997proj}, and the interpolated observables do not depend on the remaining unitary gauge freedom. We verified that both sets give identical spectra. The interpolated bands agree with the DFT bands (Fig. S2). The optical responses were computed with a modified version of the POSTW90 module that includes SHG~\citep{babuSHG} and the shift and injection currents~\citep{AhnGuoNagaosa} on a dense $130\times130\times1$ \textit{k}-mesh, which gives the same spectra as a $200\times200\times1$ mesh~(Fig. S3). The SHG susceptibility is evaluated in the length gauge~\citep{SipeSHG} using the expressions of~\citet{RashkeevSHG}, with a Lorentzian broadening, $\omega\to\omega+i\Gamma$ with $\Gamma=0.05$ eV. The code evaluates the time-reversal-odd part of SHG separately, which vanishes for all of our systems, as expected for non-magnetic materials. The shift and injection currents follow~\citet{SipeSC,Sipeijc} and~\citet{AhnGuoNagaosa} with the Wannier interpolation scheme of~\citet{IbanezSC}. The $\delta$-function in both is replaced by a Gaussian of width 0.05 eV. We use the convention of~\citet{AhnGuoNagaosa}, in which the field $\mathbf{E}(t)=\mathbf{E}(\omega)e^{-i\omega t}+c.c.$ gives the shift current $J_a=\sigma^{abc}E_b(\omega)E_c^*(\omega)$ and the injection rate $dJ_a/dt = \eta^{abc} E_b(\omega) E_c^*(\omega)$. Both $\sigma^{abc}$ and $\eta^{abc}$ are then twice their values in the convention of~\citet{Sipe2factor}, which writes these currents with an explicit factor of $2$ that collects the two frequency orderings $(\omega,-\omega)$ and $(-\omega,\omega)$. The steady-state injection current is $J_a=\tau\eta^{abc}E_bE_c^*$, where $\tau$ is the carrier relaxation time~\citep{AhnGuoNagaosa}, and $\eta$ itself does not depend on $\tau$. The spectra show $\mathrm{Im}[\eta^{abc}]$.
	
	The responses calculated for the periodic supercell of height $c$ depend on the vacuum thickness. Following~\citet{Wang&Guo}, we convert them to the response of an effective slab of thickness $Nh$, where $N$ is the number of layers and $h=6.147$~\AA{} is half the $c$ lattice constant of bulk 2H-MoS$_2$, i.e., the interlayer spacing of the bulk~\citep{THBoker2001,Wang&Guo}. In practice, $\chi^{(2)}$, $\sigma$, $\eta$ and the linear optical conductivity $\sigma^{(1)}$ were multiplied by $c/Nh$, which is $3.770$ for the ML and $2.433$ (AA) and $2.387$ (3R) for the bilayers (Table S1). The dielectric function was then obtained as $\varepsilon_{aa}(\omega) = 1 + i \sigma_{aa}^{(1)}(\omega)/\varepsilon_0\omega$. With this normalization, two identical uncoupled layers would give exactly the ML result. The ratios between bilayer and ML values therefore measure interlayer coupling and do not depend on $h$. The two-dimensional sheet response follows by multiplying the normalized values by $Nh$.
		
	\section{Results and discussion}\label{results}
	\subsection{Bulk photovoltaic effects}\label{subsub:BPVE}
	\begin{figure}
		\centering
		\includegraphics[width=\columnwidth]{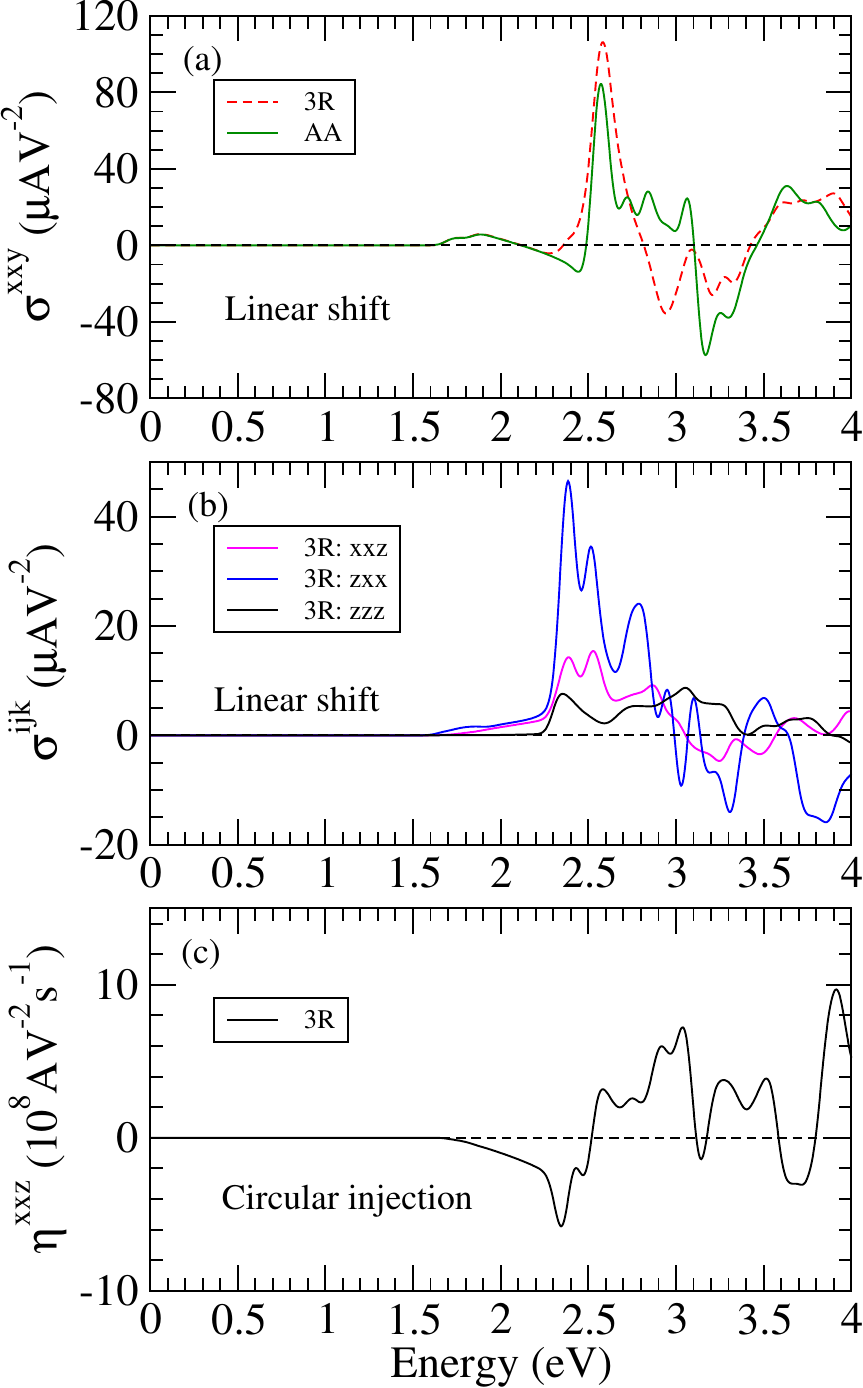}
		\caption{Bulk photovoltaic responses of the AA and 3R MoS$_2$ bilayers. (a) In-plane shift conductivity $\sigma^{xxy}$. (b) Out-of-plane shift conductivity of 3R. (c) Circular injection $\mathrm{Im}[\eta^{xxz}]$ of 3R. (b) and (c) vanish in AA by symmetry (Table~\ref{table:symmetry}).}\label{fig:BPVE}
	\end{figure}

	The in-plane shift current exists in both stackings (Fig.~\ref{fig:BPVE}(a)), peaking at 106 $\mu$A/V$^2$ (3R, $2.585$ eV) and 84 $\mu$A/V$^2$ (AA, $2.57$ eV). However, only 3R has an out-of-plane shift current (Fig.~\ref{fig:BPVE}(b)), which is dominated by $\sigma^{zxx}$. It remains small up to $\sim2.2$ eV, rises sharply above $2.2$ eV and peaks at $46.5~\mu$A/V$^2$ at $2.385$ eV. At normal incidence it drives a vertical current $J_z=\sigma^{zxx}|E(\omega)|^2$ that does not depend on the light polarization, since C$_{3v}$ requires $\sigma^{zxx}=\sigma^{zyy}$ and $\sigma^{zxy}=0$.~\citet{Yang2022} measured a polarization-independent vertical photocurrent in graphene/3R-MoS$_2$/graphene devices under $532$ nm ($2.33$ eV) excitation and concluded that the shift current is not the dominant mechanism, based on a model estimate of $\sim0.1~\mu$A/V$^2$. At this photon energy we obtain $\sigma^{zxx}=24~\mu$A/V$^2$. Because $\sigma^{zxx}$ rises sharply between $2.30$ and $2.385$ eV, from $11$ to $46.5~\mu$A/V$^2$, its value at $2.33$ eV depends on the precise peak position, which may be affected by excitonic effects not included in our independent-particle calculation. However, over this range, $\sigma^{zxx}$ remains more than an order of magnitude above the estimate of~\citet{Yang2022}. For the same bilayer devices,~\citet{Yang2022} converted the measured responsivity of $1$--$10$ mA/W into a total response of $2$--$20~\mu$A/V$^2$, without stating their field convention. Our values follow the convention of Sec.~\ref{comp}, and the common conventions for the field amplitude change these values by at most a factor of four. The calculated $\sigma^{zxx}$ is therefore of the same order as the measured total response, and the shift current may not be negligible in these devices.

	At oblique incidence $\sigma^{xxz}$ and $\sigma^{zzz}$ also contribute (Table~\ref{table:symmetry}). With $\theta$ as the angle of incidence and $\phi$ as the angle between the plane of incidence and the zigzag ($x$) axis, we write the field $\mathbf{E}(\omega)$ through its components $E_\parallel$ along the in-plane direction of the plane of incidence, $E_\perp$ in the plane of the sheet and perpendicular to the plane of incidence, and $E_z$ along the normal (Sec. S4.2). For p-polarized light, the in-plane current along the plane of incidence is
	\begin{equation}
		J_\parallel = \sigma^{xxy} E_\parallel^2 \sin{3\phi} + 2\sigma^{xxz} E_\parallel E_z,
	\end{equation}
	whose $\phi$-independent part $2\sigma^{xxz} E_\parallel E_z$ exists only in 3R. When the plane of incidence lies along zigzag $(\phi=0)$, this part is the whole of $J_\parallel$. For any linear polarization, the vertical shift current is
	\begin{equation}
		J_z = \sigma^{zxx} \left( E_\parallel^2 + E_\perp^2 \right) + \sigma^{zzz} E_z^2,
	\end{equation}
	which does not depend on $\phi$. At normal incidence $(\theta=0)$ it reduces to the polarization-independent current above. At oblique incidence, the vertical current depends on the input polarization through $\sigma^{zzz}/\sigma^{zxx}$ (Sec. S5).

	Finally, circular injection only exists in 3R (Fig.~\ref{fig:BPVE}(c)). $\eta^{xxz}$ reaches $-5.78\times10^8$~A\,V$^{-2}$s$^{-1}$ at $2.345$ eV, changes sign near $2.52$ eV and peaks at $7.22\times10^{8}$~A\,V$^{-2}$s$^{-1}$ near $3.04$ eV, which is the largest value below 3.5 eV. In contrast, all components of $\eta$ vanish in AA by symmetry. Because $\eta^{xxz}$ involves one out-of-plane field component, the current requires oblique incidence. For light incident in the \textit{xz} plane, the current flows along $y$ ($\eta^{xxz}=\eta^{yyz}$), perpendicular to the plane of incidence, and reverses sign with the photon helicity. This helicity-odd in-plane current under oblique incidence is the circular photogalvanic effect~\citep{GanichevCPGE}.

	\subsection{Second harmonic generation}\label{subsub:SHG}
	\begin{figure}
		\centering
		\includegraphics[width=\columnwidth]{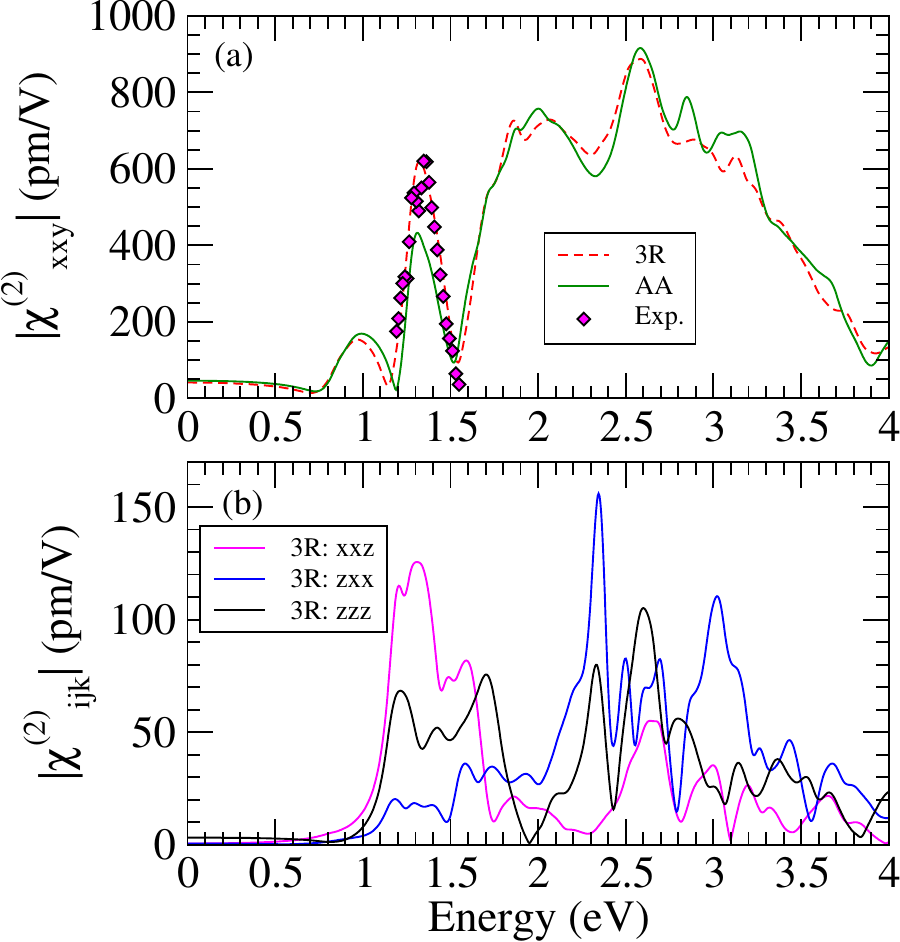}
		\caption{SHG susceptibility of the AA and 3R MoS$_2$ bilayers. (a) In-plane element $|\chi_{xxy}^{(2)}|$. Diamonds show the square root of the measured SHG intensity of a 9-nm-thick 3R-MoS$_2$ flake~\citep{Zograf2024}, scaled such that its maximum equals the calculated 3R maximum between $1.19$ and $1.55$ eV. Because the measured intensity is in arbitrary units, only its energy dependence is compared. The measured maximum lies $0.023$ eV above the calculated 3R peak at $1.325$ eV, and the measured intensity drops sharply towards $\sim1.5$ eV, as the calculated $|\chi_{xxy}^{(2)}|$ does. (b) Out-of-plane elements $|\chi_{xxz}^{(2)}|, |\chi_{zxx}^{(2)}|$ and $|\chi_{zzz}^{(2)}|$ of 3R. All three vanish in AA by symmetry (Table~\ref{table:symmetry}).}\label{fig:modSHG}
	\end{figure}
	
	Figure~\ref{fig:modSHG}(a) compares the in-plane SHG of AA and 3R. The two spectra share their main peak at $\hbar\omega=2.585$ eV, where $|\chi_{xxy}^{(2)}|=916$ pm/V (AA) and $887$ pm/V (3R), and have similar line shapes above $\sim1.6$ eV. They differ most at $\hbar\omega\approx1.33$ eV, where $|\chi_{xxy}^{(2)}|=420$ pm/V in AA and $619$ pm/V in 3R. The main peak values are large. They lie at the upper end of the $100$--$1000$ pm/V range reported for transition-metal dichalcogenides~\citep{Xu2022} and above archetypical nonlinear crystals such as GaAs ($\approx 340$ pm/V) and LiNbO$_3$ ($\approx 50$ pm/V)~\citep{Shoji1997,Zograf2024}.
	
	The peak at $\hbar\omega\approx1.33$ eV is a two-photon resonance, since $2\hbar\omega=2.66$ eV coincides with the main peak of $\mathrm{Im}[\varepsilon_{xx}]$ ($2.60$--$2.70$ eV, Table~\ref{table:ratio}). In MoS$_2$, this peak arises from band nesting~\citep{CarvalhoBandNesting} and gives the strong C absorption peak~\citep{KozawaBandNestingExp}. The measured SHG of a 9-nm-thick 3R-MoS$_2$ flake peaks at a pump wavelength of $910$--$920$ nm ($\hbar\omega=1.35$--$1.36$ eV) and has been assigned to the C exciton at $2\omega$~\citep{Zograf2024} (Fig.~\ref{fig:modSHG}(a)), and the SHG excitation spectrum of a $4.2$-nm-thick 3R flake shows its band-nesting peak at a second-harmonic wavelength of $\sim470$ nm ($\hbar\omega\approx1.32$ eV)~\citep{Xu2022}. Both lie within $0.04$ eV of our 3R peak without any scissors correction. The SHG resonances at the A and B excitons ($\hbar\omega\approx0.9$--$1.0$ eV) have been observed in 3R flakes~\citep{Zhao2016,Xu2022}, but these are bound excitons and lie outside the independent-particle approximation. Absolute magnitudes are harder to compare, since measured $|\chi^{(2)}|$ of MoS$_2$ have differed by orders of magnitude between experiments~\citep{Wang&Guo,AutereML2018} and depend on the substrate and the setup~\citep{Merano2015}.
	
	In 3R the out-of-plane components are sizable (Fig.~\ref{fig:modSHG}(b)). $|\chi_{xxz}|$ reaches $125.6$ pm/V at $1.31$ eV, $|\chi_{zxx}|=156$ pm/V at $2.35$ eV and $|\chi_{zzz}|=105$ pm/V near $2.6$ eV, i.e., $12$--$18$\% of the in-plane peak. In AA all three vanish identically. The real and imaginary parts of all four elements are shown in Fig. S4. 
	
	At normal incidence $E_z=0$, and a uniform sheet of $P_z$ does not radiate along the normal~\citep{SipePolarization}. As a result, both stackings give $I\propto|\chi_{xxy}^{(2)}|^2 \sin^2{3\phi}$ for parallel polarizers, where $\phi$ is the angle between the polarization and the zigzag axis. Normal-incidence SHG therefore cannot distinguish AA from 3R, and only the overall intensity differs (Sec.~\ref{coupling}). At oblique incidence, with the sample rotated about $z$ and $\phi$ being the angle between the plane of incidence and the zigzag ($x$) axis, the p-polarized second harmonic for p- or s-polarized input (pp or sp) takes the form~\citep{He2022,Chen2026,SipePolarization}
	\begin{equation}
		I\propto |A\sin{3\phi} + B|^2 = |A|^2 \left[ (\sin{3\phi} + \mathrm{Re}[r])^2 + (\mathrm{Im}[r])^2 \right],
		\label{eq:AB-real_imag}
	\end{equation}
	where $A\propto\chi_{xxy}^{(2)}$, the $\phi$-independent term $B$ contains only the out-of-plane elements, and $r=B/A$. For a free-standing sheet observed in reflection at an angle of incidence $\theta$ (Sec. S4),
	\begin{equation}
		\begin{aligned}
			r_{pp} &= \tan{\theta} \frac{2\chi_{xxz}^{(2)}-\chi_{zxx}^{(2)}-\chi_{zzz}^{(2)}\tan^2{\theta}}{\chi_{xxy}^{(2)}}, \\
			r_{sp} &= \tan{\theta} \frac{\chi_{zxx}^{(2)}}{\chi_{xxy}^{(2)}}.
		\end{aligned}
		\label{eq:r_pp_r_sp}
	\end{equation}
	The s-polarized second harmonic (ps and ss) contains no out-of-plane element and is $\propto\cos^2{3\phi}$ in both stackings (Sec. S4). In AA, $B=0$ by symmetry and every pattern has six equal lobes with zeros. Earlier calculations wrote these patterns with real susceptibilities~\citep{He2022,Chen2026}, for which the zeros survive whenever $|r|<1$. The calculated susceptibilities are complex, and near resonances their relative phases change the pattern even when the symmetry does not~\citep{GuoRohAhn2026}. From Eq.~(\ref{eq:AB-real_imag}), $\mathrm{Re}[r]$ makes alternate lobes unequal, while $\mathrm{Im}[r]$ lifts the zeros to $|A|^2(\mathrm{Im}[r])^2$ (Sec. S4.9). Below the two-photon absorption edge, at half of the direct gap, the susceptibilities are purely dispersive~\citep{Wang&Guo}. Then $r$ is real, and for $|r|<1$ the 3R pattern keeps its zeros, which move from $\sin{3\phi}=0$ to $\sin{3\phi}=-r$ (Sec. S4.9).
	
	\begin{figure}
		\centering
		\includegraphics[width=\columnwidth]{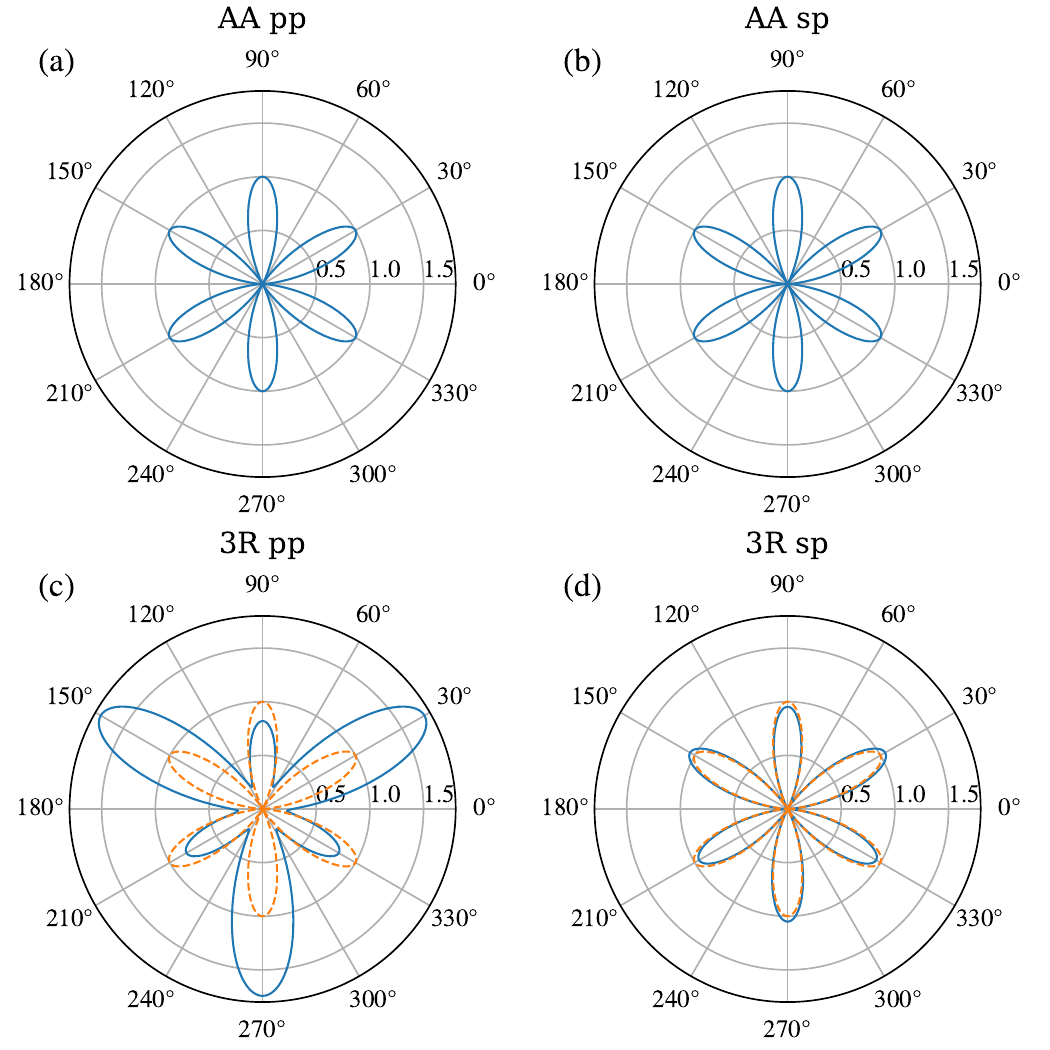}
		\caption{Polarization-resolved SHG azimuthal patterns of (a, b) AA and (c, d) 3R MoS$_2$ bilayers at $\hbar\omega=1.475$ eV ($\approx840$ nm) and $\theta=45^\circ$ in reflection, for pp (a, c) and sp (b, d). The first letter is the input and the second the output polarization. Each pattern is divided by $|A|^2$, the peak of its $B=0$ pattern (Eq.~(\ref{eq:AB-real_imag}), dashed lines), which coincides with the AA pattern by symmetry.}
		\label{fig:SHG-petals}
	\end{figure}
	
	Figure~\ref{fig:SHG-petals} shows the pp and sp patterns for $\theta=45^\circ$ at $1.475$ eV ($\approx840$ nm), the excitation wavelength of the SHG measurements in~\citet{Yang2026}. For 3R, $r_{pp}=0.23+i0.48$. The pp pattern shows three large lobes $(\phi=30^\circ,150^\circ,270^\circ)$ alternating with three small ones $(\phi=90^\circ,210^\circ,330^\circ)$, with a ratio of $2.1$ between their heights, and its minima stay at $13$\% of the maximum. If $r$ were real with the same modulus, the lobe ratio would be $\sim 10.7$ and the minima would reach zero intensity. The phase of $r$ therefore changes the pattern qualitatively. For sp, $r_{sp}=0.024-i0.029$, and the pattern is almost indistinguishable from AA at this wavelength. In AA, our calculation gives $|r|<10^{-5}$ at all energies. Inverting the sample $(z\rightarrow-z)$ reverses $B$ and swaps the large and small lobes without changing their ratio, since it turns one 3R domain type into the other (AB$\leftrightarrow$BA)~\citep{Chen2026}. Since $r\propto1/\chi_{xxy}^{(2)}$, both the pp and the sp patterns of 3R change quickly with wavelength near minima of $|\chi_{xxy}^{(2)}|$, and their full energy dependence is given in Sec. S4.
	
	\subsection{Interlayer coupling}\label{coupling}
	Because all responses are normalized by $Nh$ (Sec.~\ref{comp}), two uncoupled layers would reproduce the ML values exactly, and deviations of the bilayer-to-ML ratios from 1 measure the effect of interlayer coupling.
	
	\begin{table*}
		\caption{Main peak values of the in-plane responses of the ML and of the AA and 3R MoS$_2$ bilayers, normalized by $Nh$ (Sec.~\ref{comp}), and their ratios to the ML. A ratio of 1 corresponds to two uncoupled layers.}\label{table:ratio}
		\renewcommand{\arraystretch}{1.2}
		\begin{tabular*}{\textwidth}{@{\extracolsep{\fill}}lccccc@{}}
			\hline\hline
			Quantity (energy range)  &  ML (Fig. S8)  & AA  &  3R  &  AA/ML  &  3R/ML\\ 
			\hline
			$\mathrm{Im}[\varepsilon_{xx}]$ main peak (2.6--2.7 eV) & 45.98 & 37.36 & 35.32 & 0.81 & 0.77\\
			$|\chi_{xxy}|$ (pm/V) (2.59--2.63 eV) & 995.4 & 915.8 & 887.3 & 0.92 & 0.89\\
			$\sigma^{xxy}$ ($\mu$A/V$^2$) (2.57--2.64 eV) & 117.6 & 84.3 & 106.2 & 0.72 & 0.90\\
			$z$ components of $\chi^{(2)},\sigma$ and $\eta$ & 0 (D$_{3h}$) & 0 (D$_{3h}$) & $\ne$0 (C$_{3v}$) & -- & --\\
			\hline\hline
		\end{tabular*}
	\end{table*}
	
	Table~\ref{table:ratio} compares the normalized peak values of the bilayers with those of the ML. Relative to the ML, the main peak of $\mathrm{Im}[\varepsilon_{xx}]$ is reduced by $19\%$ (AA) and $23\%$ (3R), the main $|\chi_{xxy}^{(2)}|$ peak by $8\%$ (AA) and $11\%$ (3R), and the main in-plane shift current peak by $28\%$ (AA) and $10\%$ (3R). The sheet susceptibility of the bilayer is $2h$ times its normalized value, twice the thickness of the ML. The peak SH intensity of the AA bilayer relative to the ML is therefore $|2\times0.92|^2\approx3.4$ and $|2\times0.89|^2\approx3.2$ for 3R. This is consistent with the increased SH intensity reported for AA and 3R bilayers relative to ML~\citep{Yang2026} and with the quadratic layer scaling of SH intensity in 3R stacks~\citep{Zhao2016}. At the 840 nm ($1.475$ eV) excitation of~\citet{Yang2026} we obtain bilayer/ML intensity ratios of 1.3 (AA) and 4.0 (3R). However, this energy lies on a steep flank of the minimum near $1.5$ eV in Fig.~\ref{fig:modSHG}, where any small shift in energy changes $|\chi^{(2)}|$ strongly. Measured SHG magnitudes also depend on the sample, the substrate and the setup, and vary widely between experiments~\citep{Wang&Guo,Merano2015}. The absolute SH intensity at a single wavelength is therefore not a reliable test to identify parallel stacking, which is why we focus on the symmetry-forbidden elements.
	
	\subsection{Electronic structure}\label{bandstructure}
\begin{figure}
	\centering
	\includegraphics[width=\columnwidth]{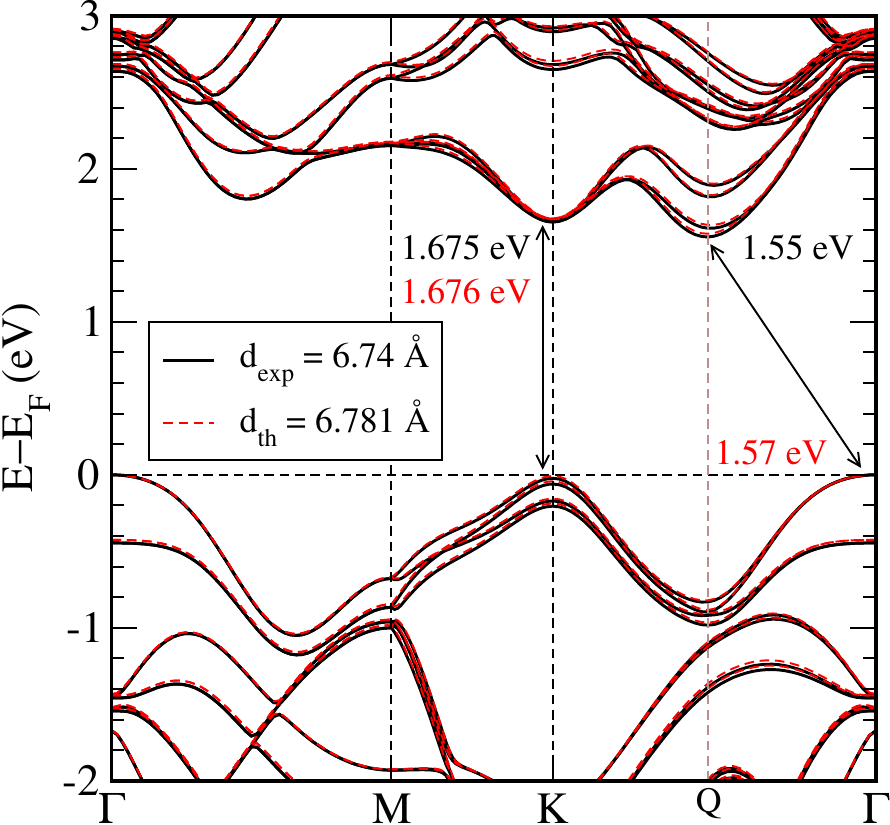}
	\caption{Band structure of the AA MoS$_2$ bilayer at the experimental ($d_{\mathrm{Mo\text{--}Mo}}=6.74$~\AA{}, black solid lines) and theoretical ($6.781$~\AA{}, red dashed lines) interlayer distances. Arrows mark the direct gap at K and the indirect gap from $\Gamma$ to Q at the experimental (black) and theoretical (red) distances.}\label{fig:bandstructure}
	\end{figure}

	ARPES on AA bilayers places the valence-band top at K about 57 meV above $\Gamma$, i.e., a direct gap~\citep{Yang2026}. In PBE the order of the two valence-band maxima depends on $d$ within the experimental uncertainty. At $d=6.74$~\AA, $\Gamma$ lies 23 meV above K. At our theoretical minimum ($d=6.781$~\AA), $\Gamma$ lies 8 meV above K, and the order reverses near $d\approx6.80$~\AA. In all these cases the conduction-band minimum lies at Q, between K and $\Gamma$, and our band gap remains indirect. The direct gap at K changes by less than $2$ meV between $d=6.74$~\AA{} and $d=6.781$~\AA{} ($1.675$ and $1.676$ eV), and the band structure shows no significant change between the two choices (Fig.~\ref{fig:bandstructure}). Since the measured K and $\Gamma$ maxima differ by only $\sim57$ meV~\citep{Yang2026}, and the optical responses arise from vertical transitions whose energies hardly change with $d$, we expect this difference in valence-band order to have no significant effect on the spectra.
	
	The vertical gaps at K ($1.695$ (ML), $1.675$ (AA) and $1.633$ eV (3R)) lie $\sim$0.19--0.30 eV below the measured A excitons: $1.939$ eV for hBN-encapsulated ML~\citep{Goryca2019}, $1.88$ (ML) and $1.87$ eV (AA) in $77$ K photoluminescence on SiO$_2$~\citep{Yang2026}, and $1.918/1.929$ eV for the two layers of an hBN-encapsulated 3R bilayer at $8$ K~\citep{Liang2022}. We nevertheless present unshifted spectra, since a scissors shift closing this difference would move the two-photon C resonance of the SHG to $\sim$1.43--1.48 eV, away from the measured 1.32--1.36 eV~\citep{Xu2022,Zograf2024} that our unshifted spectrum reproduces (Sec.~\ref{subsub:SHG}).
	
	\subsection{Scope of the predictions}
	The on/off fingerprints in Table~\ref{table:symmetry} follow from the point groups alone. They therefore hold for any calculation or measurement of the electric-dipole response of a sheet that keeps its symmetry, independent of how accurately the magnitudes are computed. A substrate breaks $\sigma_h$, and for a supported AA sheet these responses are therefore no longer strictly forbidden. The magnitudes depend on the independent-particle approximation and on the Wannier basis. Bound excitons are absent from our spectra (Sec.~\ref{subsub:SHG}).
	
	\section{Conclusions}\label{conclusions}
	AA and 3R MoS$_2$ bilayers have nearly identical in-plane responses, but every response with an out-of-plane index is forbidden in AA by its horizontal mirror plane and is finite in 3R. The clearest consequence is in the photocurrent. 3R carries a vertical shift current that at normal incidence does not depend on the linear polarization and reaches ${\sim}24~\mu$A/V$^2$ at $532$ nm, more than an order of magnitude above the model estimate used for graphene/3R-MoS$_2$/graphene devices and of the same order as their measured total photoresponse~\citep{Yang2022}. The shift current may therefore contribute to their vertical photocurrent. 3R also carries a helicity-dependent circular injection current at oblique incidence, which AA lacks entirely. In SHG, the unshifted independent-particle spectrum places the two-photon C resonance of 3R within 0.04 eV of experiment. At oblique incidence the in-plane and out-of-plane susceptibilities of 3R acquire different phases above the two-photon absorption edge, which lifts the zeros of the 3R pattern, an effect that is absent when the susceptibilities are taken as real. With the normalization of Sec.~\ref{comp}, interlayer coupling reduces all in-plane responses, most strongly the in-plane shift current of AA ($28$\%, against $10$\% in 3R). The in-plane SHG of AA is nevertheless as large as that of 3R ($916$ (AA) and $887$ pm/V (3R) at the main peak) and it keeps the single tensor element of the ML without any out-of-plane element. Since AA bilayers can now be grown, a vertical photocurrent, a circular photogalvanic current or oblique-incidence SHG can each distinguish AA from 3R, with the vertical photocurrent the most direct of the three.

	\section*{Declaration of competing interest}
	The authors declare no competing interest.
	
	\section*{Data availability}
	Data will be made available on request.
	
	\section*{Declaration of generative AI and AI-assisted technologies in the manuscript preparation process}
	During the preparation of this manuscript, the authors used Claude (Anthropic) to cross-check consistency and formatting between the main text and the supplementary material and to improve the readability of the manuscript. The authors reviewed and edited all content and take full responsibility for the published article.
	
	\section*{Acknowledgments}
	We thank Dr. Tilo Yang for bringing his recent interesting paper on AA MoS$_2$ bilayer~\citep{Yang2026} to our attention.
	
	Funding: This work was supported by the National Science and Technology Council, Taiwan and the National Center for Theoretical Sciences, Taiwan.

	
	

	
	\bibliographystyle{unsrtnat}
	
	\bibliography{MoS2-refs}

\begin{thebibliography}{44}
\providecommand{\natexlab}[1]{#1}
\providecommand{\url}[1]{\texttt{#1}}
\expandafter\ifx\csname urlstyle\endcsname\relax
  \providecommand{\doi}[1]{doi: #1}\else
  \providecommand{\doi}{doi: \begingroup \urlstyle{rm}\Url}\fi

\bibitem[Zhao et~al.(2016)Zhao, Ye, Suzuki, Ye, Zhu, Xiao, Wang, Iwasa, and
  Zhang]{Zhao2016}
M.~Zhao, Z.~Ye, R.~Suzuki, Y.~Ye, H.~Zhu, J.~Xiao, Y.~Wang, Y.~Iwasa, and
  X.~Zhang.
\newblock Atomically phase-matched second-harmonic generation in a {2D}
  crystal.
\newblock \emph{Light Sci. Appl.}, 5\penalty0 (8):\penalty0 e16131, 2016.
\newblock \doi{10.1038/lsa.2016.131}.

\bibitem[Xu et~al.(2022)Xu, Trovatello, Mooshammer, Shao, Zhang, Yao, Basov,
  Cerullo, and Schuck]{Xu2022}
X.~Xu, C.~Trovatello, F.~Mooshammer, Y.~Shao, S.~Zhang, K.~Yao, D.~N. Basov,
  G.~Cerullo, and P.~J. Schuck.
\newblock Towards compact phase-matched and waveguided nonlinear optics in
  atomically layered semiconductors.
\newblock \emph{Nat. Photonics}, 16\penalty0 (10):\penalty0 698--706, 2022.
\newblock \doi{10.1038/s41566-022-01053-4}.

\bibitem[Zograf et~al.(2024)Zograf, Polyakov, Bancerek, Antosiewicz,
  K{\"u}{\c{c}}{\"u}k{\"o}z, and Shegai]{Zograf2024}
G.~Zograf, A.~Y. Polyakov, M.~Bancerek, T.~J. Antosiewicz,
  B.~K{\"u}{\c{c}}{\"u}k{\"o}z, and T.~O. Shegai.
\newblock Combining ultrahigh index with exceptional nonlinearity in resonant
  transition metal dichalcogenide nanodisks.
\newblock \emph{Nat. Photonics}, 18\penalty0 (7):\penalty0 751--757, 2024.
\newblock \doi{10.1038/s41566-024-01444-9}.

\bibitem[Dong et~al.(2023)Dong, Yang, Yoshii, Matsuoka, Kitamura, Hasegawa,
  Ogawa, Morimoto, Ideue, and Iwasa]{Dong2023}
Y.~Dong, M.-M. Yang, M.~Yoshii, S.~Matsuoka, S.~Kitamura, T.~Hasegawa,
  N.~Ogawa, T.~Morimoto, T.~Ideue, and Y.~Iwasa.
\newblock Giant bulk piezophotovoltaic effect in {3R}-{MoS$_2$}.
\newblock \emph{Nat. Nanotechnol.}, 18\penalty0 (1):\penalty0 36--41, 2023.
\newblock \doi{10.1038/s41565-022-01252-8}.

\bibitem[Yang et~al.(2022)Yang, Wu, Zhou, Liang, Siu, Ideue, Awan, Watanabe,
  Taniguchi, Iwasa, Franz, and Ye]{Yang2022}
D.~Yang, J.~Wu, B.~T. Zhou, J.~Liang, T.~Siu, T.~Ideue, K.~M. Awan,
  K.~Watanabe, T.~Taniguchi, Y.~Iwasa, M.~Franz, and Z.~Ye.
\newblock Spontaneous-polarization-induced photovoltaic effect in
  rhombohedrally stacked {MoS$_2$}.
\newblock \emph{Nat. Photonics}, 16\penalty0 (6):\penalty0 469--474, 2022.
\newblock \doi{10.1038/s41566-022-01008-9}.

\bibitem[Yang et~al.(2026)Yang, Chen, Zhang, Huang, Kuo, Chen, Li, Chao,
  Hennighausen, Dien, Wei, Wu, Yen, Chuang, Wei, Kong, Lu, Lin, and
  Lan]{Yang2026}
T.~H. Yang, I.-T. Chen, M.-J. Zhang, J.-Y. Huang, T.-H. Kuo, S.-Y. Chen, H.-Y.
  Li, Y.-C. Chao, Z.~B. Hennighausen, V.~K. Dien, H.-W. Wei, M.-C. Wu, H.-W.
  Yen, T.-H. Chuang, D.-H. Wei, J.~Kong, T.-H. Lu, K.-I. Lin, and Y.-W. Lan.
\newblock Stacking-induced direct band gap in {CVD}-grown {1H} {MoS$_2$}
  bilayers.
\newblock \emph{Nature}, 658:\penalty0 71--77, 2026.
\newblock \doi{10.1038/s41586-026-11069-3}.

\bibitem[Ahn et~al.(2020)Ahn, Guo, and Nagaosa]{AhnGuoNagaosa}
J.~Ahn, G.-Y. Guo, and N.~Nagaosa.
\newblock Low-frequency divergence and quantum geometry of the bulk
  photovoltaic effect in topological semimetals.
\newblock \emph{Phys. Rev. X}, 10\penalty0 (4):\penalty0 041041, 2020.
\newblock \doi{10.1103/PhysRevX.10.041041}.

\bibitem[Liu et~al.(2025)Liu, Zhao, Ye, Liang, Zhao, Guan, Fu, Wang, Xie, Lu,
  Xu, Zhen, Meixner, Liu, Gou, Zhang, and Li]{Liu2025}
Y.~Liu, Y.~Zhao, F.~Ye, L.~Liang, T.~Zhao, Z.~Guan, J.~Fu, J.-P. Wang, X.~Xie,
  R.~Lu, C.-Y. Xu, L.~Zhen, A.~J. Meixner, F.~Liu, G.~Gou, D.~Zhang, and Y.~Li.
\newblock Determining the dipole orientation of second harmonic generation in
  {3R-MoS$_2$} for enhanced nonlinear susceptibility.
\newblock \emph{ACS Nano}, 19\penalty0 (35):\penalty0 31882--31893, 2025.
\newblock \doi{10.1021/acsnano.5c11386}.

\bibitem[He et~al.(2022)He, Zhu, Huang, Du, Qi, Zhou, Zhao, and Xu]{He2022}
C.~He, L.~Zhu, Y.~Huang, W.~Du, M.~Qi, Y.~Zhou, Q.~Zhao, and X.~Xu.
\newblock Accurately controlling angle-resolved second harmonic generation by
  stacking orders from a {MoS$_2$} homobilayer.
\newblock \emph{J. Phys. Chem. C}, 126\penalty0 (25):\penalty0 10584--10592,
  2022.
\newblock \doi{10.1021/acs.jpcc.2c02778}.

\bibitem[Chen et~al.(2026)Chen, Li, Bao, Lei, Ding, Xie, and Chen]{Chen2026}
Q.~Chen, S.-Q. Li, X.~Bao, Z.~Lei, J.~Ding, Y.~Xie, and Y.~Chen.
\newblock Programmable {SHG} switching enabled by sliding ferroelectricity in
  bilayer {MoS$_2$}.
\newblock \emph{J. Chem. Phys.}, 164\penalty0 (19):\penalty0 194108, 2026.
\newblock \doi{10.1063/5.0335337}.

\bibitem[Patra and Cocchi(2026)]{Patra2026}
S.~Patra and C.~Cocchi.
\newblock Symmetry-based design rules for second-harmonic generation in stacked
  and twisted {MoS$_2$} bilayers.
\newblock \emph{Phys. Rev. B}, 114\penalty0 (22):\penalty0 225412, 2026.
\newblock \doi{10.1103/ldws-7yvc}.

\bibitem[Xiao et~al.(2022)Xiao, Gao, Jiang, Gan, Zhang, and
  Li]{Xiao2022-3R-BPVE}
R.-C. Xiao, Y.~Gao, H.~Jiang, W.~Gan, C.~Zhang, and H.~Li.
\newblock Non-synchronous bulk photovoltaic effect in two-dimensional
  interlayer-sliding ferroelectrics.
\newblock \emph{npj Comput. Mater.}, 8\penalty0 (1):\penalty0 138, 2022.
\newblock \doi{10.1038/s41524-022-00828-1}.

\bibitem[Inacio et~al.(2026)Inacio, Esteve-Paredes, {Martins Quintela}, Paz,
  and Palacios]{InacioBPVE2026}
G.~J. Inacio, J.~J. Esteve-Paredes, M.~F.~C. {Martins Quintela}, W.~S. Paz, and
  J.~J. Palacios.
\newblock Enabling the bulk photovoltaic effect in centrosymmetric materials
  through an external electric field.
\newblock \emph{Phys. Rev. B}, 113\penalty0 (8):\penalty0 085423, 2026.
\newblock \doi{10.1103/nmr8-gstt}.

\bibitem[Bagaglini et~al.(2026)Bagaglini, Tresca, Bisti, and
  Profeta]{Bagaglini2026}
M.~Bagaglini, C.~Tresca, F.~Bisti, and G.~Profeta.
\newblock Twistronic control of shift current in multilayer moir{\'e} system.
\newblock arXiv preprint arXiv:2606.16416, 2026.

\bibitem[Roy et~al.(2026)Roy, Cuono, and Picozzi]{RoyMoSe2}
R.~Roy, G.~Cuono, and S.~Picozzi.
\newblock Bulk photovoltaic effect in {MoSe$_2$} and {Janus} {MoSSe} sliding
  ferroelectrics.
\newblock \emph{Phys. Rev. B}, 113\penalty0 (16):\penalty0 165427, 2026.
\newblock \doi{10.1103/2pvc-zj4c}.

\bibitem[B{\"o}ker et~al.(2001)B{\"o}ker, Severin, M{\"u}ller, Janowitz,
  Manzke, Vo{\ss{}}, Kr{\"u}ger, Mazur, and Pollmann]{THBoker2001}
T.~B{\"o}ker, R.~Severin, A.~M{\"u}ller, C.~Janowitz, R.~Manzke, D.~Vo{\ss{}},
  P.~Kr{\"u}ger, A.~Mazur, and J.~Pollmann.
\newblock Band structure of {MoS$_2$}, {MoSe$_2$}, and $\alpha$-{MoTe$_2$}:
  Angle-resolved photoelectron spectroscopy and ab initio calculations.
\newblock \emph{Phys. Rev. B}, 64\penalty0 (23):\penalty0 235305, 2001.
\newblock \doi{10.1103/PhysRevB.64.235305}.

\bibitem[Wang and Guo(2015)]{Wang&Guo}
C.-Y. Wang and G.-Y. Guo.
\newblock Nonlinear optical properties of transition-metal dichalcogenide
  {MX$_2$} ({M} = {Mo}, {W}; {X} = {S}, {Se}) monolayers and trilayers from
  first-principles calculations.
\newblock \emph{J. Phys. Chem. C}, 119\penalty0 (23):\penalty0 13268--13276,
  2015.
\newblock \doi{10.1021/acs.jpcc.5b01866}.

\bibitem[Gallego et~al.(2019)Gallego, Etxebarria, Elcoro, Tasci, and
  Perez-Mato]{MTENSOR}
S.~V. Gallego, J.~Etxebarria, L.~Elcoro, E.~S. Tasci, and J.~M. Perez-Mato.
\newblock {Automatic calculation of symmetry-adapted tensors in magnetic and
  non-magnetic materials: a new tool of the Bilbao Crystallographic Server}.
\newblock \emph{Acta Crystallogr. A}, 75\penalty0 (3):\penalty0 438--447, 2019.
\newblock \doi{10.1107/S2053273319001748}.

\bibitem[Perdew et~al.(1996)Perdew, Burke, and Ernzerhof]{GGA}
J.~P. Perdew, K.~Burke, and M.~Ernzerhof.
\newblock Generalized gradient approximation made simple.
\newblock \emph{Phys. Rev. Lett.}, 77\penalty0 (18):\penalty0 3865--3868, 1996.
\newblock \doi{10.1103/PhysRevLett.77.3865}.

\bibitem[Bl{\"o}chl(1994)]{PAW}
P.~E. Bl{\"o}chl.
\newblock Projector augmented-wave method.
\newblock \emph{Phys. Rev. B}, 50\penalty0 (24):\penalty0 17953--17979, 1994.
\newblock \doi{10.1103/PhysRevB.50.17953}.

\bibitem[Kresse and Hafner(1993)]{VASP1}
G.~Kresse and J.~Hafner.
\newblock Ab initio molecular dynamics for liquid metals.
\newblock \emph{Phys. Rev. B}, 47\penalty0 (1):\penalty0 558(R)--561(R), 1993.
\newblock \doi{10.1103/PhysRevB.47.558}.

\bibitem[Kresse and Furthm{\"u}ller(1996)]{VASP2}
G.~Kresse and J.~Furthm{\"u}ller.
\newblock Efficient iterative schemes for ab initio total-energy calculations
  using a plane-wave basis set.
\newblock \emph{Phys. Rev. B}, 54\penalty0 (16):\penalty0 11169--11186, 1996.
\newblock \doi{10.1103/PhysRevB.54.11169}.

\bibitem[Grimme et~al.(2010)Grimme, Antony, Ehrlich, and Krieg]{IVDWD3}
S.~Grimme, J.~Antony, S.~Ehrlich, and H.~Krieg.
\newblock A consistent and accurate ab initio parametrization of density
  functional dispersion correction ({DFT-D}) for the 94 elements {H-Pu}.
\newblock \emph{J. Chem. Phys.}, 132\penalty0 (15):\penalty0 154104, 2010.
\newblock \doi{10.1063/1.3382344}.

\bibitem[Iba{\~n}ez-Azpiroz et~al.(2018)Iba{\~n}ez-Azpiroz, Tsirkin, and
  Souza]{IbanezSC}
J.~Iba{\~n}ez-Azpiroz, S.~S. Tsirkin, and I.~Souza.
\newblock Ab initio calculation of the shift photocurrent by {Wannier}
  interpolation.
\newblock \emph{Phys. Rev. B}, 97\penalty0 (24):\penalty0 245143, 2018.
\newblock \doi{10.1103/PhysRevB.97.245143}.

\bibitem[Yates et~al.(2007)Yates, Wang, Vanderbilt, and
  Souza]{WanInterpolation}
J.~R. Yates, X.~Wang, D.~Vanderbilt, and I.~Souza.
\newblock Spectral and {Fermi} surface properties from {Wannier} interpolation.
\newblock \emph{Phys. Rev. B}, 75\penalty0 (19):\penalty0 195121, 2007.
\newblock \doi{10.1103/PhysRevB.75.195121}.

\bibitem[Pizzi et~al.(2020)Pizzi, Vitale, Arita, Bl{\"u}gel, Freimuth,
  G{\'e}ranton, Gibertini, Gresch, Johnson, Koretsune, et~al.]{Wannier90}
G.~Pizzi, V.~Vitale, R.~Arita, S.~Bl{\"u}gel, F.~Freimuth, G.~G{\'e}ranton,
  M.~Gibertini, D.~Gresch, C.~Johnson, T.~Koretsune, et~al.
\newblock {Wannier}90 as a community code: new features and applications.
\newblock \emph{J. Phys.: Condens. Matter}, 32\penalty0 (16):\penalty0 165902,
  2020.
\newblock \doi{10.1088/1361-648X/ab51ff}.

\bibitem[Marzari et~al.(2012)Marzari, Mostofi, Yates, Souza, and
  Vanderbilt]{Marzari2012review}
N.~Marzari, A.~A. Mostofi, J.~R. Yates, I.~Souza, and D.~Vanderbilt.
\newblock Maximally localized {Wannier} functions: Theory and applications.
\newblock \emph{Rev. Mod. Phys.}, 84\penalty0 (4):\penalty0 1419--1475, 2012.
\newblock \doi{10.1103/RevModPhys.84.1419}.

\bibitem[Marzari and Vanderbilt(1997)]{Marzari1997proj}
N.~Marzari and D.~Vanderbilt.
\newblock Maximally localized generalized {Wannier} functions for composite
  energy bands.
\newblock \emph{Phys. Rev. B}, 56\penalty0 (20):\penalty0 12847, 1997.
\newblock \doi{10.1103/PhysRevB.56.12847}.

\bibitem[Prasad et~al.(2024)Prasad, Liu, and Guo]{babuSHG}
B.~B. Prasad, G.-F. Liu, and G.-Y. Guo.
\newblock Magnetism-induced second-order nonlinear optical responses in
  multiferroic {BiFeO$_3$}.
\newblock \emph{Phys. Rev. B}, 110\penalty0 (1):\penalty0 014422, 2024.
\newblock \doi{10.1103/PhysRevB.110.014422}.

\bibitem[Aversa and Sipe(1995)]{SipeSHG}
C.~Aversa and J.~E. Sipe.
\newblock Nonlinear optical susceptibilities of semiconductors: Results with a
  length-gauge analysis.
\newblock \emph{Phys. Rev. B}, 52\penalty0 (20):\penalty0 14636--14645, 1995.
\newblock \doi{10.1103/PhysRevB.52.14636}.

\bibitem[Rashkeev et~al.(1998)Rashkeev, Lambrecht, and Segall]{RashkeevSHG}
S.~N. Rashkeev, W.~R.~L. Lambrecht, and B.~Segall.
\newblock Efficient ab initio method for the calculation of frequency-dependent
  second-order optical response in semiconductors.
\newblock \emph{Phys. Rev. B}, 57\penalty0 (7):\penalty0 3905--3919, 1998.
\newblock \doi{10.1103/PhysRevB.57.3905}.

\bibitem[Nastos and Sipe(2006)]{SipeSC}
F.~Nastos and J.~E. Sipe.
\newblock Optical rectification and shift currents in {GaAs} and {GaP}
  response: Below and above the band gap.
\newblock \emph{Phys. Rev. B}, 74\penalty0 (3):\penalty0 035201, 2006.
\newblock \doi{10.1103/PhysRevB.74.035201}.

\bibitem[Nastos and Sipe(2010)]{Sipeijc}
F.~Nastos and J.~E. Sipe.
\newblock Optical rectification and current injection in unbiased
  semiconductors.
\newblock \emph{Phys. Rev. B}, 82\penalty0 (23):\penalty0 235204, 2010.
\newblock \doi{10.1103/PhysRevB.82.235204}.

\bibitem[Sipe and Shkrebtii(2000)]{Sipe2factor}
J.~E. Sipe and A.~I. Shkrebtii.
\newblock Second-order optical response in semiconductors.
\newblock \emph{Phys. Rev. B}, 61\penalty0 (8):\penalty0 5337--5352, 2000.
\newblock \doi{10.1103/PhysRevB.61.5337}.

\bibitem[Ganichev and Prettl(2003)]{GanichevCPGE}
S.~D. Ganichev and W.~Prettl.
\newblock Spin photocurrents in quantum wells.
\newblock \emph{J. Phys.: Condens. Matter}, 15\penalty0 (20):\penalty0
  R935--R983, 2003.
\newblock \doi{10.1088/0953-8984/15/20/204}.

\bibitem[Shoji et~al.(1997)Shoji, Kondo, Kitamoto, Shirane, and Ito]{Shoji1997}
I.~Shoji, T.~Kondo, A.~Kitamoto, M.~Shirane, and R.~Ito.
\newblock Absolute scale of second-order nonlinear-optical coefficients.
\newblock \emph{J. Opt. Soc. Am. B}, 14\penalty0 (9):\penalty0 2268--2294,
  1997.
\newblock \doi{10.1364/JOSAB.14.002268}.

\bibitem[Carvalho et~al.(2013)Carvalho, Ribeiro, and
  Castro~Neto]{CarvalhoBandNesting}
A.~Carvalho, R.~M. Ribeiro, and A.~H. Castro~Neto.
\newblock Band nesting and the optical response of two-dimensional
  semiconducting transition metal dichalcogenides.
\newblock \emph{Phys. Rev. B}, 88\penalty0 (11):\penalty0 115205, 2013.
\newblock \doi{10.1103/PhysRevB.88.115205}.

\bibitem[Kozawa et~al.(2014)Kozawa, Kumar, Carvalho, Amara, Zhao, Wang, Toh,
  Ribeiro, Castro~Neto, Matsuda, et~al.]{KozawaBandNestingExp}
D.~Kozawa, R.~Kumar, A.~Carvalho, K.~K. Amara, W.~Zhao, S.~Wang, M.~Toh, R.~M.
  Ribeiro, A.~H. Castro~Neto, K.~Matsuda, et~al.
\newblock Photocarrier relaxation pathway in two-dimensional semiconducting
  transition metal dichalcogenides.
\newblock \emph{Nat. Commun.}, 5\penalty0 (1):\penalty0 4543, 2014.
\newblock \doi{10.1038/ncomms5543}.

\bibitem[Autere et~al.(2018)Autere, Jussila, Marini, Saavedra, Dai,
  S{\"a}yn{\"a}tjoki, Karvonen, Yang, Amirsolaimani, Norwood, Peyghambarian,
  Lipsanen, Kieu, {Garc{\'{\i}}a}~de Abajo, and Sun]{AutereML2018}
A.~Autere, H.~Jussila, A.~Marini, J.~R.~M. Saavedra, Y.~Dai,
  A.~S{\"a}yn{\"a}tjoki, L.~Karvonen, H.~Yang, B.~Amirsolaimani, R.~A. Norwood,
  N.~Peyghambarian, H.~Lipsanen, K.~Kieu, F.~J. {Garc{\'{\i}}a}~de Abajo, and
  Z.~Sun.
\newblock Optical harmonic generation in monolayer group-{VI} transition metal
  dichalcogenides.
\newblock \emph{Phys. Rev. B}, 98\penalty0 (11):\penalty0 115426, 2018.
\newblock \doi{10.1103/PhysRevB.98.115426}.

\bibitem[Merano(2016)]{Merano2015}
M.~Merano.
\newblock Nonlinear optical response of a two-dimensional atomic crystal.
\newblock \emph{Opt. Lett.}, 41\penalty0 (1):\penalty0 187--190, 2016.
\newblock \doi{10.1364/OL.41.000187}.

\bibitem[Sipe et~al.(1987)Sipe, Moss, and van Driel]{SipePolarization}
J.~E. Sipe, D.~J. Moss, and H.~M. van Driel.
\newblock Phenomenological theory of optical second- and third-harmonic
  generation from cubic centrosymmetric crystals.
\newblock \emph{Phys. Rev. B}, 35\penalty0 (3):\penalty0 1129--1141, 1987.
\newblock \doi{10.1103/PhysRevB.35.1129}.

\bibitem[Guo et~al.(2026)Guo, Roh, and Ahn]{GuoRohAhn2026}
X.~Guo, C.~J. Roh, and Y.~Ahn.
\newblock Symmetry-resolved second harmonic generation in quantum and
  functional materials.
\newblock \emph{Prog. Quantum Electron.}, 110:\penalty0 100662, 2026.
\newblock \doi{10.1016/j.pquantelec.2026.100662}.

\bibitem[Goryca et~al.(2019)Goryca, Li, Stier, Taniguchi, Watanabe, Courtade,
  Shree, Robert, Urbaszek, Marie, et~al.]{Goryca2019}
M.~Goryca, J.~Li, A.~V. Stier, T.~Taniguchi, K.~Watanabe, E.~Courtade,
  S.~Shree, C.~Robert, B.~Urbaszek, X.~Marie, et~al.
\newblock Revealing exciton masses and dielectric properties of monolayer
  semiconductors with high magnetic fields.
\newblock \emph{Nat. Commun.}, 10\penalty0 (1):\penalty0 4172, 2019.
\newblock \doi{10.1038/s41467-019-12180-y}.

\bibitem[Liang et~al.(2022)Liang, Yang, Wu, Dadap, Watanabe, Taniguchi, and
  Ye]{Liang2022}
J.~Liang, D.~Yang, J.~Wu, J.~I. Dadap, K.~Watanabe, T.~Taniguchi, and Z.~Ye.
\newblock Optically probing the asymmetric interlayer coupling in
  rhombohedral-stacked {MoS$_2$} bilayer.
\newblock \emph{Phys. Rev. X}, 12\penalty0 (4):\penalty0 041005, 2022.
\newblock \doi{10.1103/PhysRevX.12.041005}.

\end{thebibliography}


\begin{thebibliography}{12}
\providecommand{\natexlab}[1]{#1}
\providecommand{\url}[1]{\texttt{#1}}
\expandafter\ifx\csname urlstyle\endcsname\relax
  \providecommand{\doi}[1]{doi: #1}\else
  \providecommand{\doi}{doi: \begingroup \urlstyle{rm}\Url}\fi

\bibitem[B{\"o}ker et~al.(2001)B{\"o}ker, Severin, M{\"u}ller, Janowitz,
  Manzke, Vo{\ss{}}, Kr{\"u}ger, Mazur, and Pollmann]{THBoker2001}
T.~B{\"o}ker, R.~Severin, A.~M{\"u}ller, C.~Janowitz, R.~Manzke, D.~Vo{\ss{}},
  P.~Kr{\"u}ger, A.~Mazur, and J.~Pollmann.
\newblock Band structure of {MoS$_2$}, {MoSe$_2$}, and $\alpha$-{MoTe$_2$}:
  Angle-resolved photoelectron spectroscopy and ab initio calculations.
\newblock \emph{Phys. Rev. B}, 64\penalty0 (23):\penalty0 235305, 2001.
\newblock \doi{10.1103/PhysRevB.64.235305}.

\bibitem[Wang and Guo(2015)]{Wang&Guo}
C.-Y. Wang and G.-Y. Guo.
\newblock Nonlinear optical properties of transition-metal dichalcogenide
  {MX$_2$} ({M} = {Mo}, {W}; {X} = {S}, {Se}) monolayers and trilayers from
  first-principles calculations.
\newblock \emph{J. Phys. Chem. C}, 119\penalty0 (23):\penalty0 13268--13276,
  2015.
\newblock \doi{10.1021/acs.jpcc.5b01866}.

\bibitem[Yang et~al.(2026)Yang, Chen, Zhang, Huang, Kuo, Chen, Li, Chao,
  Hennighausen, Dien, Wei, Wu, Yen, Chuang, Wei, Kong, Lu, Lin, and
  Lan]{Yang2026}
T.~H. Yang, I.-T. Chen, M.-J. Zhang, J.-Y. Huang, T.-H. Kuo, S.-Y. Chen, H.-Y.
  Li, Y.-C. Chao, Z.~B. Hennighausen, V.~K. Dien, H.-W. Wei, M.-C. Wu, H.-W.
  Yen, T.-H. Chuang, D.-H. Wei, J.~Kong, T.-H. Lu, K.-I. Lin, and Y.-W. Lan.
\newblock Stacking-induced direct band gap in {CVD}-grown {1H} {MoS$_2$}
  bilayers.
\newblock \emph{Nature}, 658:\penalty0 71--77, 2026.
\newblock \doi{10.1038/s41586-026-11069-3}.

\bibitem[Sipe et~al.(1987)Sipe, Moss, and van Driel]{SipePolarization}
J.~E. Sipe, D.~J. Moss, and H.~M. van Driel.
\newblock Phenomenological theory of optical second- and third-harmonic
  generation from cubic centrosymmetric crystals.
\newblock \emph{Phys. Rev. B}, 35\penalty0 (3):\penalty0 1129--1141, 1987.
\newblock \doi{10.1103/PhysRevB.35.1129}.

\bibitem[He et~al.(2022)He, Zhu, Huang, Du, Qi, Zhou, Zhao, and Xu]{He2022}
C.~He, L.~Zhu, Y.~Huang, W.~Du, M.~Qi, Y.~Zhou, Q.~Zhao, and X.~Xu.
\newblock Accurately controlling angle-resolved second harmonic generation by
  stacking orders from a {MoS$_2$} homobilayer.
\newblock \emph{J. Phys. Chem. C}, 126\penalty0 (25):\penalty0 10584--10592,
  2022.
\newblock \doi{10.1021/acs.jpcc.2c02778}.

\bibitem[Chen et~al.(2026)Chen, Li, Bao, Lei, Ding, Xie, and Chen]{Chen2026}
Q.~Chen, S.-Q. Li, X.~Bao, Z.~Lei, J.~Ding, Y.~Xie, and Y.~Chen.
\newblock Programmable {SHG} switching enabled by sliding ferroelectricity in
  bilayer {MoS$_2$}.
\newblock \emph{J. Chem. Phys.}, 164\penalty0 (19):\penalty0 194108, 2026.
\newblock \doi{10.1063/5.0335337}.

\bibitem[Merano(2016)]{Merano2015}
M.~Merano.
\newblock Nonlinear optical response of a two-dimensional atomic crystal.
\newblock \emph{Opt. Lett.}, 41\penalty0 (1):\penalty0 187--190, 2016.
\newblock \doi{10.1364/OL.41.000187}.

\bibitem[Gallego et~al.(2019)Gallego, Etxebarria, Elcoro, Tasci, and
  Perez-Mato]{MTENSOR}
S.~V. Gallego, J.~Etxebarria, L.~Elcoro, E.~S. Tasci, and J.~M. Perez-Mato.
\newblock {Automatic calculation of symmetry-adapted tensors in magnetic and
  non-magnetic materials: a new tool of the Bilbao Crystallographic Server}.
\newblock \emph{Acta Crystallogr. A}, 75\penalty0 (3):\penalty0 438--447, 2019.
\newblock \doi{10.1107/S2053273319001748}.

\bibitem[Patra and Cocchi(2026)]{Patra2026}
S.~Patra and C.~Cocchi.
\newblock Symmetry-based design rules for second-harmonic generation in stacked
  and twisted {MoS$_2$} bilayers.
\newblock \emph{Phys. Rev. B}, 114\penalty0 (22):\penalty0 225412, 2026.
\newblock \doi{10.1103/ldws-7yvc}.

\bibitem[Boyd(2008)]{Boyd2008}
R.~W. Boyd.
\newblock \emph{Nonlinear Optics}.
\newblock Academic Press, 3rd edition, 2008.
\newblock ISBN 978-0-12-369470-6.
\newblock URL
  \url{https://www.sciencedirect.com/book/monograph/9780123694706/nonlinear-optics}.

\bibitem[Guo et~al.(2026)Guo, Roh, and Ahn]{GuoRohAhn2026}
X.~Guo, C.~J. Roh, and Y.~Ahn.
\newblock Symmetry-resolved second harmonic generation in quantum and
  functional materials.
\newblock \emph{Prog. Quantum Electron.}, 110:\penalty0 100662, 2026.
\newblock \doi{10.1016/j.pquantelec.2026.100662}.

\bibitem[Ahn et~al.(2020)Ahn, Guo, and Nagaosa]{AhnGuoNagaosa}
J.~Ahn, G.-Y. Guo, and N.~Nagaosa.
\newblock Low-frequency divergence and quantum geometry of the bulk
  photovoltaic effect in topological semimetals.
\newblock \emph{Phys. Rev. X}, 10\penalty0 (4):\penalty0 041041, 2020.
\newblock \doi{10.1103/PhysRevX.10.041041}.

\end{thebibliography}
	
	
	
\end{document}


\begin{center}
	{\Large Supplementary Material}\\[4pt]
	{\large Nonlinear Optical Hallmarks of Layer-Stacking in MoS$_2$ Bilayers}\\[4pt]
	Aatif Ahmad and Guang-Yu Guo
\end{center}

\tableofcontents

\section{Structures}\label{sec:structures}
Table~\ref{table:structures} lists the cells used for the ML, AA and 3R bilayers. All share $a=3.16$~\AA{}~\citep{THBoker2001} and $2z=3.172$~\AA{}~\citep{Wang&Guo} and $20$~\AA{} of vacuum between the outermost S planes. All responses are normalized to an effective thickness $Nh$, i.e., multiplied by $c/Nh$ with $h=6.147$~\AA{} and $N$ the number of layers (main text, Sec.~II\,B).
\begin{table}[ht]
	\centering
	\caption{Cells and atomic positions (fractional in-plane coordinates). Layer 2 lies $d_{\mathrm{Mo}\text{--}\mathrm{Mo}}$ above layer 1, and $c=d_{\mathrm{Mo}\text{--}\mathrm{Mo}}+2z+20$~\AA{} is the supercell height.}
	\begin{tabular}{llll}
		\toprule
		& ML & AA bilayer & 3R bilayer \\
		\midrule
		$d_{\mathrm{Mo}\text{--}\mathrm{Mo}}$~(\AA) & -- & 6.74 & 6.17 \\
		PBE-D3 minimum of $d_{\mathrm{Mo}\text{--}\mathrm{Mo}}$~(\AA) & -- & 6.781 & 6.21 \\
		$c$~(\AA) & 23.172 & 29.912 & 29.342 \\
		Normalization factor & $c/h=3.770$ & $c/2h=2.433$ & $c/2h=2.387$ \\
		Mo (layer 1) & $(1/3, 2/3)$ & $(1/3, 2/3)$ & $(1/3, 2/3)$ \\
		S (layer 1) & $(2/3, 1/3), \pm z$ & $(2/3, 1/3), \pm z$ & $(2/3, 1/3), \pm z$ \\
		Mo (layer 2) & -- & $(1/3, 2/3)$ & $(2/3, 1/3)$ \\
		S (layer 2) & -- & $(2/3, 1/3), \pm z$ & $(0, 0), \pm z$ \\
		\bottomrule
	\end{tabular}
	\label{table:structures}
\end{table}

\begin{figure}
	\centering
	\includegraphics[width=0.8\textwidth]{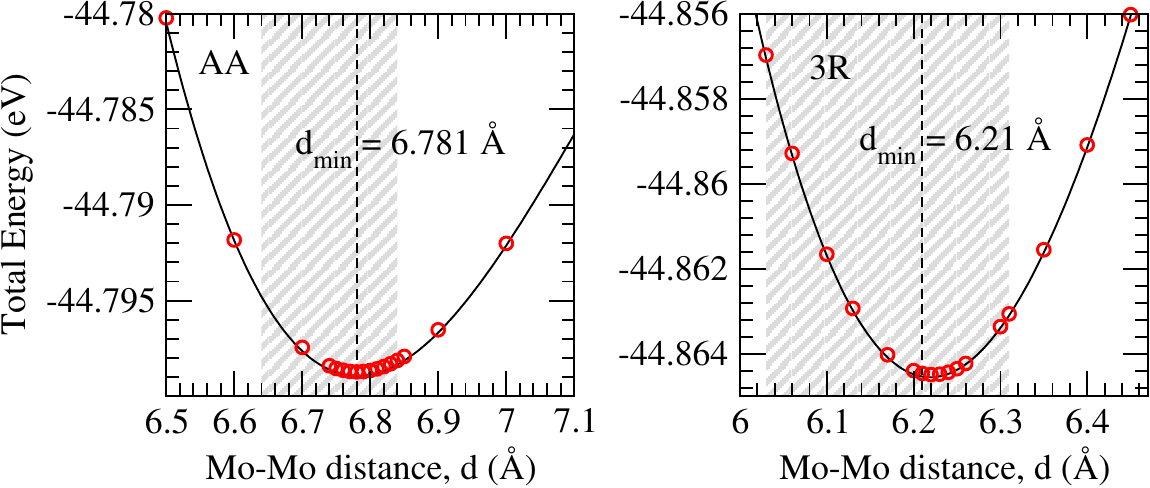}
	\caption{Theoretical total energy per cell of the AA and 3R MoS$_2$ bilayers versus the Mo--Mo interlayer distance $d$. Circles: calculated energies. Lines: cubic polynomial fits, $E=a_0 + a_1 d + a_2 d^2 + a_3 d^3$. Shaded: experimental ranges~\citep{Yang2026}. Dashed lines: fitted minima, $6.781$~\AA{} (AA) and $6.21$~\AA{} (3R).}\label{fig:check-gs}
\end{figure}

\section{Wannier interpolation and convergence}\label{sec:wannier}
\begin{figure}[!ht]
	\centering
	\includegraphics[width=0.75\textwidth]{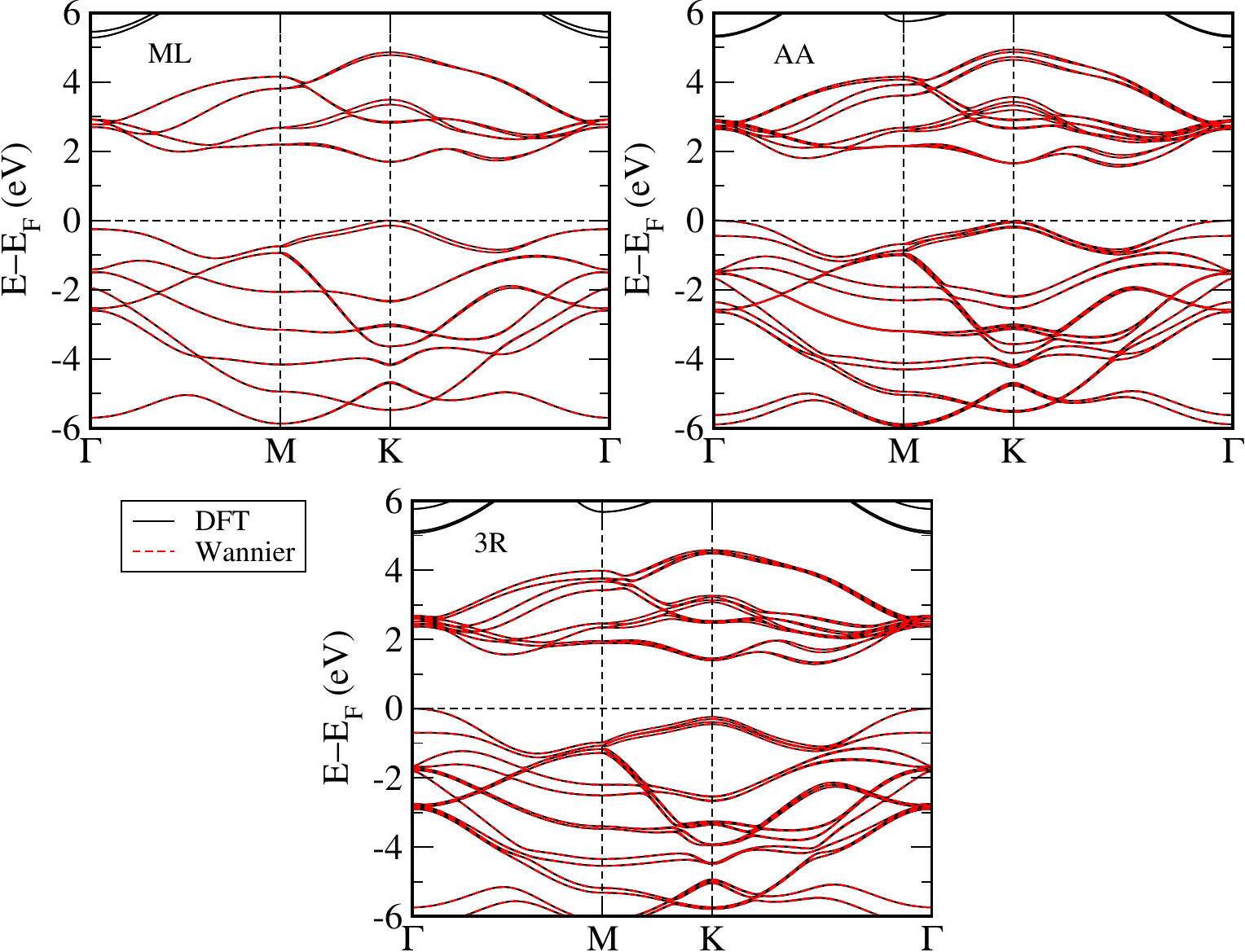}
	\caption{Wannier-interpolated (red dashed lines) and DFT (black solid lines) band structures of the MoS$_2$ ML, AA and 3R bilayers.}
	\label{fig:wannier-interpolation}
\end{figure}

\begin{figure}[htbp]
	\centering
	\subcaptionbox{In-plane SHG, $|\chi^{(2)}_{xxy}|$.\label{fig:kconv-a}}[0.48\textwidth]{\includegraphics[width=0.47\textwidth]{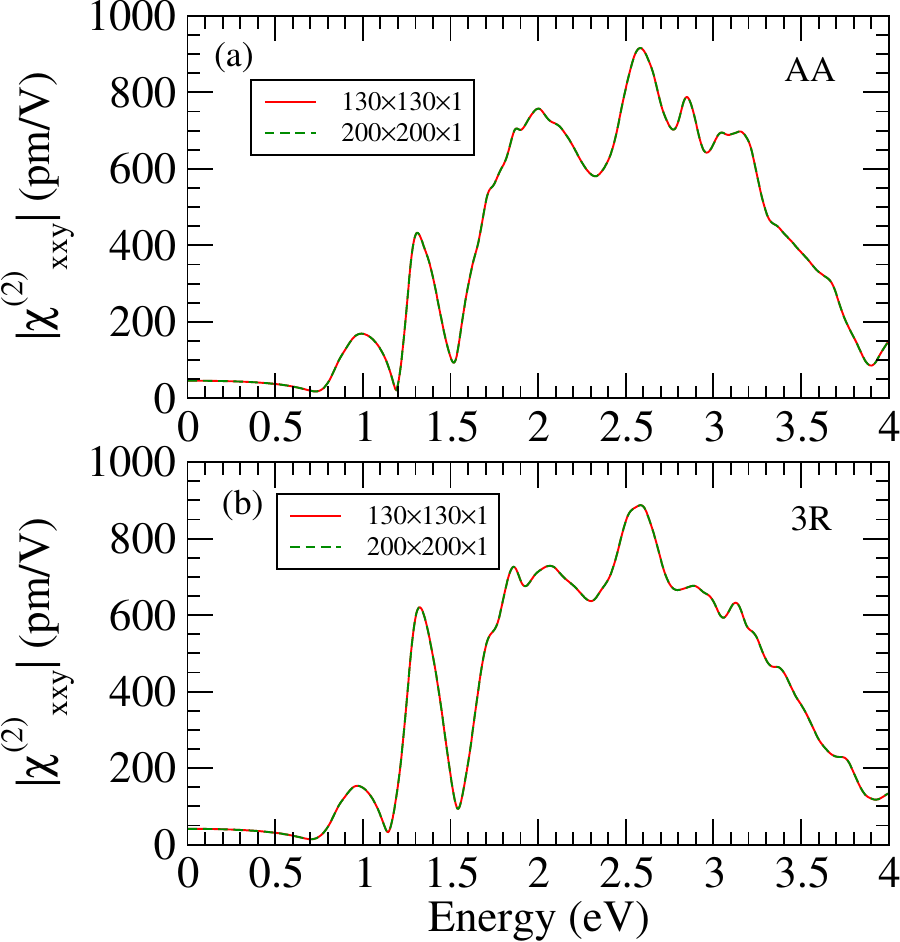}}\hfill
	\subcaptionbox{In-plane shift conductivity, $\sigma^{xxy}$.\label{fig:kconv-b}}[0.48\textwidth]{\includegraphics[width=0.47\textwidth]{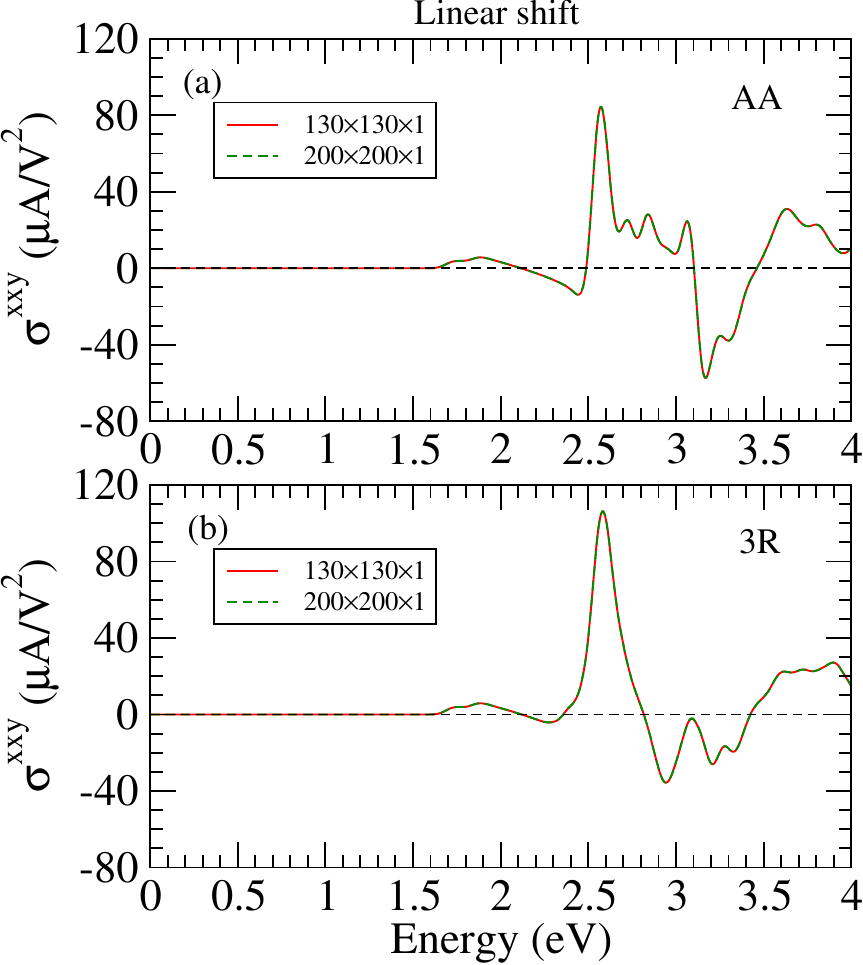}}\\[6pt]
	\subcaptionbox{Out-of-plane SHG elements of 3R.\label{fig:kconv-c}}[0.48\textwidth]{\includegraphics[width=0.47\textwidth]{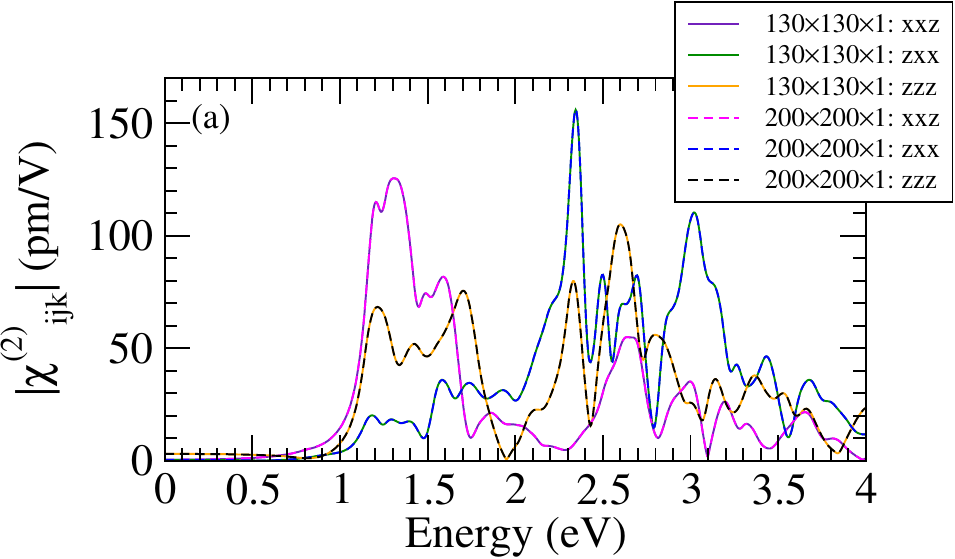}}\hfill
	\subcaptionbox{Out-of-plane shift conductivity and circular injection of 3R.\label{fig:kconv-d}}[0.48\textwidth]{\includegraphics[width=0.47\textwidth]{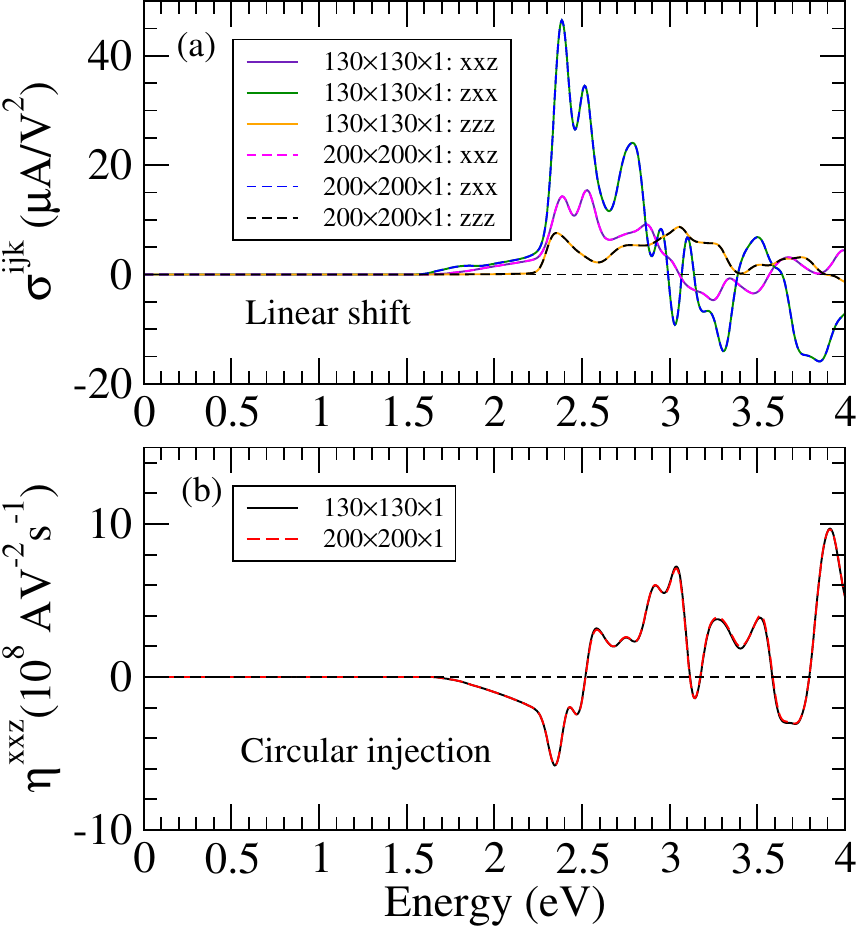}}
	\caption{Convergence with respect to the interpolation $k$-mesh: spectra on $130\times130\times1$ (solid) and $200\times200\times1$ (dashed) meshes for the AA and 3R MoS$_2$ bilayers.}
	\label{fig:k-convergence}
\end{figure}

\section{SHG spectra: real and imaginary parts}
\begin{figure}[htbp]
	\centering
	\subcaptionbox{$\mathrm{Re}[\chi_{xxy}^{(2)}]$ and $\mathrm{Im}[\chi_{xxy}^{(2)}]$.\label{fig:full-SHG-in-plane}}[0.48\textwidth]{\includegraphics[width=0.47\textwidth]{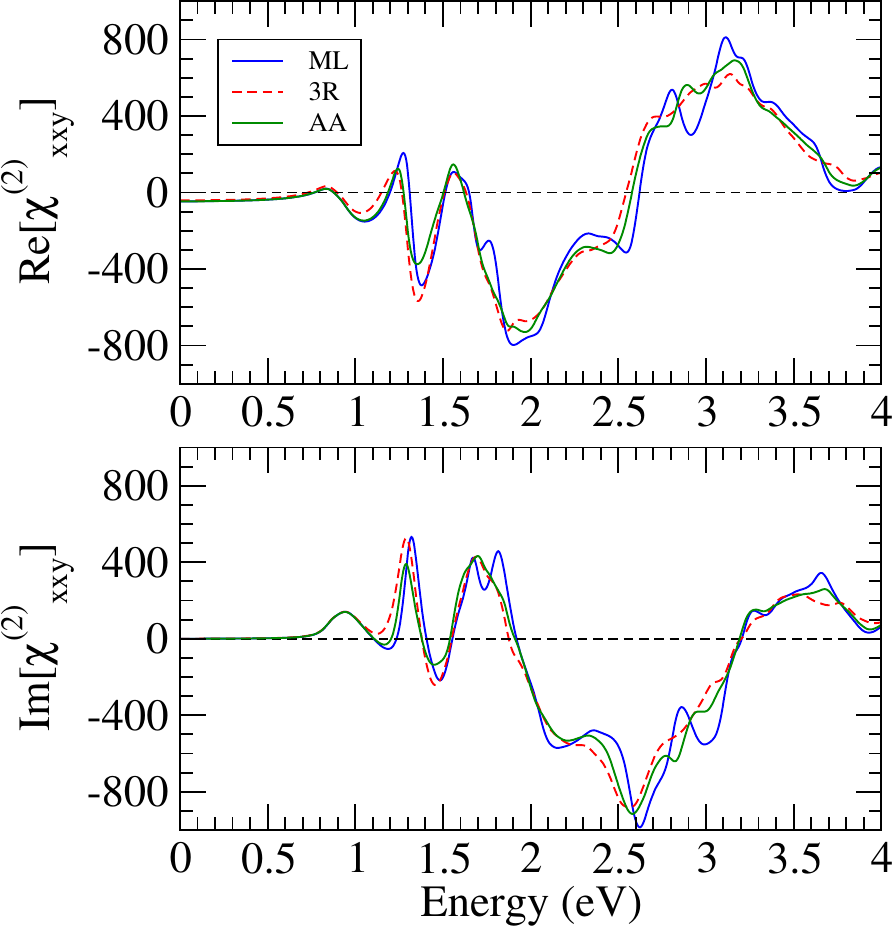}}\hfill
	\subcaptionbox{Re and Im for $\chi_{xxz}^{(2)}$, $\chi_{zxx}^{(2)}$, $\chi_{zzz}^{(2)}$ of 3R.\label{fig:full-SHG-out-of-plane}}[0.48\textwidth]{\includegraphics[width=0.47\textwidth]{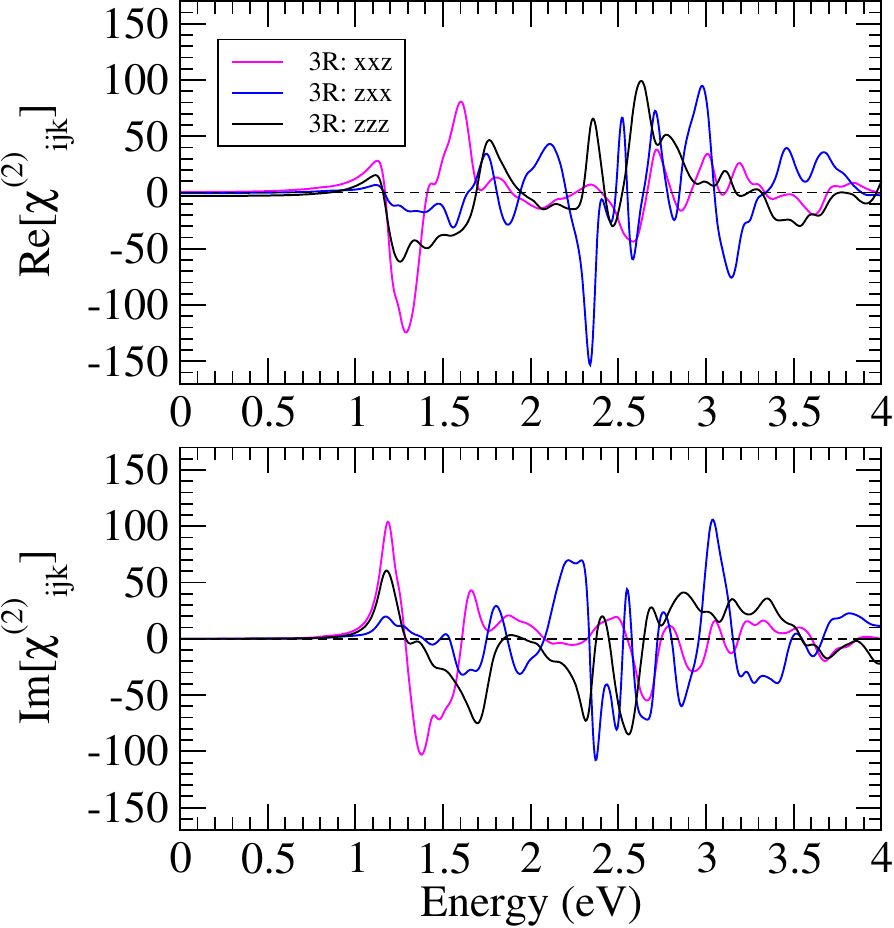}}
	\caption{Real and imaginary parts of the SHG susceptibility, normalized by $Nh$. (a) In-plane element of the ML and of the AA and 3R MoS$_2$ bilayers. (b) Out-of-plane elements of the 3R MoS$_2$ bilayer, which vanish in AA and in the ML by symmetry.}\label{fig:ReIm-SHG}
\end{figure}

\section{Polarization-resolved SHG at oblique incidence}
Here, we contract the symmetry-allowed $\chi^{(2)}$ tensors of AA (D$_{3h}$) and 3R (C$_{3v}$) with the incident field, project the second-harmonic (SH) polarization on the s and p directions of the outgoing beam, and obtain the azimuthal SH pattern for the four input/output polarizations (Table~\ref{table:outputPolarization}).
\begin{itemize}
	\item ps and ss: $I\propto\cos^2{3\phi}$ in both stackings, no out-of-plane element.
	\item pp and sp: $I\propto|A\sin{3\phi}+B|^2$. The $\phi$-independent term B contains only out-of-plane elements. It vanishes in AA and is finite in 3R. The ratio $r=B/A$ is given in Eqs.~(\ref{eq:r_pp}) and (\ref{eq:r_sp}).
	\item In Sec.~\ref{sec:reading-pattern}, we work out how $r$ shows up in a single azimuthal scan and under what conditions the zeros of the pattern survive, and Sec.~\ref{sec:wavelength_dependence} gives the dependence on wavelength.
\end{itemize}
The same functional forms are the standard result for SHG from a surface with 3m (C$_{3v}$) symmetry, e.g. Si(111)~\citep{SipePolarization}, and were used for MoS$_2$ bilayers by~\citet{He2022} and~\citet{Chen2026} with real susceptibilities.

\paragraph{Assumptions:}
\begin{enumerate}
	\item Electric-dipole response of a free-standing sheet of zero thickness in vacuum. The only field acting on the sheet is the incident field with no Fresnel factors, i.e., the free-standing limit ($n_1=n_2=1$, $n$: refractive index) of the zero-thickness-sheet model of~\citet{Merano2015}. 
	\item Vacuum on both sides. The SH wave then keeps the in-plane wave vector $2k\sin\theta$ and leaves at the same angle $\theta$, in the plane of incidence.
	\item Overall prefactors ($\varepsilon_0$, $|E|^2$) are dropped since they cancel in $r$ and in all ratios within one azimuthal scan.
\end{enumerate}

\subsection{Setup}

\paragraph{Axes:} $x$ along zigzag (a$_1$), $y$ along armchair, $z$ out of plane.

\paragraph{Nonzero SHG elements:}Table I of the manuscript~\citep{MTENSOR,Patra2026,SipePolarization}. Since $E_jE_k$ is symmetric in $j$ and $k$, only the part of $\chi_{ijk}$ symmetric in its last two indices contributes, i.e., $\chi_{ijk}=\chi_{ikj}$ (intrinsic permutation symmetry~\citep{Boyd2008}). This gives $\chi_{xzx}=\chi_{xxz}$ and $\chi_{yzy}=\chi_{yyz}$. From here on, $\chi\equiv\chi_{xxy}$ and the superscript $(2)$ is dropped.
\begin{table}[ht]
	\centering
	\caption{Nonzero SHG elements with $x$ along zigzag.}
	\begin{tabular}{lll}
		\toprule
		Stacking & Point Group & Nonzero elements \\
		\midrule
		ML, AA & D$_{3h}$ & $\chi_{xxy}=\chi_{xyx}=\chi_{yxx}=-\chi_{yyy}\equiv\chi$ \\
		3R & C$_{3v}$ & D$_{3h}$ set + $\chi_{xxz}=\chi_{yyz};\chi_{zxx}=\chi_{zyy};\chi_{zzz}$ \\
		\bottomrule
	\end{tabular}
	\label{table:symmetryelements}
\end{table}

\paragraph{Second harmonic polarization:}~\citep{Boyd2008}
\begin{equation}
	P_i(2\omega)=\sum_{j,k}\chi_{ijk}E_j(\omega)E_k(\omega)
	\label{eq:shg-polarization}
\end{equation}

\paragraph{Geometry:} The optics stay fixed and the sample rotates about $z$. The plane of incidence makes an angle $\phi$ with the $x$ axis, and $\theta$ is the angle of incidence measured from $z$ ($\theta=0$: normal incidence). The unit vectors attached to the plane of incidence can be written as,
\begin{equation}
	\begin{aligned}
		\hat{e}_\parallel&=(\cos\phi,\sin\phi,0)\qquad
		\hat{e}_\perp&=(-\sin\phi,\cos\phi,0)\qquad
		\hat{z}&=(0,0,1).
	\end{aligned}
	\label{eq:unit-vectors}
\end{equation}
$\hat{e}_\parallel$ is the in-plane direction of the plane of incidence, $\hat{e}_\perp$ is the $s$-direction (azimuth $\phi+90^\circ$).

\subsection{Input field and second-order polarization}
\paragraph{Frame change:}
Defining $E_\parallel=\mathbf{E}\cdot\hat{e}_\parallel$, and $E_\perp=\mathbf{E}\cdot\hat{e}_\perp$,
\begin{equation}
	\begin{aligned}
		E_\parallel&=E_x\cos\phi+E_y\sin\phi & E_x&=E_\parallel\cos\phi-E_\perp\sin\phi \\
		E_\perp&=-E_x\sin\phi+E_y\cos\phi & E_y&=E_\parallel\sin\phi+E_\perp\cos\phi \\
	\end{aligned}
	\label{eq:framechangeExEy}
\end{equation}
and $E_z$ is unchanged. The same relations hold for $\mathbf{P}$.

\paragraph{Incident beam:}
The beam comes from $z>0$ and travels towards the sheet at $z=0$.
\begin{equation}
	\hat{k}_{in}=\sin\theta\hat{e}_\parallel-\cos\theta\hat{z}.
	\label{eq:k-in}
\end{equation}
The field is perpendicular to $\hat{k}_{in}$. The p unit vector lies in the plane of incidence, $\hat{p}_{in}=\cos\theta\hat{e}_{\parallel}+\sin\theta\hat{z}$, and the s unit vector is $\hat{s}=\hat{e}_\perp$, which gives Table~\ref{table:incidentEFpolarizationcomponents}. Only the relative sign of $E_\parallel$ and $E_z$ matters, because every term of Eq.~\ref{eq:shg-polarization} is quadratic in $\mathbf{E}$. A beam coming from $z<0$ gives $E_z=-E\sin\theta$, which is equivalent to $z\rightarrow-z$ (Sec.~\ref{sec:reading-pattern}).

\begin{table}[ht]
	\centering
	\caption{Incident field components. E is the amplitude of $\mathbf{E}$.}
	\begin{tabular}{lccccc}
		\toprule
		&$E_x$ & $E_y$ & $E_z$ & $E_\parallel$ & $E_\perp$ \\
		\midrule
		p-in & $E\cos\theta\cos\phi$ & $E\cos\theta\sin\phi$ & $E\sin\theta$ & $E\cos\theta$ & $0$ \\
		s-in &$-E\sin\phi$ & $E\cos\phi$ & $0$ & $0$  & $E$  \\
		\bottomrule
	\end{tabular}
	\label{table:incidentEFpolarizationcomponents}
\end{table}

\paragraph{Polarization in the crystal frame:} using Table~\ref{table:symmetryelements},
\begin{equation*}
	\begin{aligned}
		P_x&=\chi_{xxy} E_xE_y + \chi_{xyx} E_yE_x + \chi_{xxz} E_xE_z + \chi_{xzx} E_zE_x \\
		P_y&=\chi_{yxx} E_x^2 + \chi_{yyy} E_y^2 + \chi_{yyz} E_yE_z + \chi_{yzy} E_zE_y \\
		P_z&=\chi_{zxx} E_x^2 + \chi_{zyy} E_y^2 + \chi_{zzz} E_z^2 \\
	\end{aligned}
\end{equation*}

This simplifies to
\begin{equation}
	\begin{aligned}
		P_x&=2\chi E_xE_y + 2\chi_{xxz}E_xE_z \\
		P_y&=\chi(E_x^2-E_y^2) + 2\chi_{xxz}E_yE_z \\
		P_z&=\chi_{zxx}(E_x^2+E_y^2) + \chi_{zzz}E_z^2 \\
	\end{aligned}
	\label{eq:PxPyPz-general}
\end{equation}

\subsection{p-input}\label{sec:p-in}
Substituting $E_x=E_\parallel\cos\phi, E_y=E_\parallel\sin\phi$ from Table~\ref{table:incidentEFpolarizationcomponents} into Eq.~\ref{eq:PxPyPz-general},
\begin{equation}
	\begin{aligned}
		P_x&=\chi E_\parallel^2 \sin{2\phi} + 2\chi_{xxz}E_\parallel E_z \cos\phi \\
		P_y&=\chi E_\parallel^2 \cos{2\phi} + 2\chi_{xxz}E_\parallel E_z \sin\phi \\
		P_z&=\chi_{zxx}E_\parallel^2+\chi_{zzz}E_z^2 \\
	\end{aligned}
\end{equation}
Projecting on $\hat{e}_\parallel$ and $\hat{e}_\perp$, with $\sin{2\phi}\cos\phi+\cos{2\phi}\sin\phi=\sin{3\phi}$ and $\cos{2\phi}\cos\phi-\sin{2\phi}\sin\phi=\cos{3\phi}$,
\begin{equation}
	\begin{aligned}
		P_\parallel&=\chi E_\parallel^2 \sin{3\phi} + 2\chi_{xxz}E_\parallel E_z \\
		P_\perp&=\chi E_\parallel^2 \cos{3\phi} \\
		P_z&=\chi_{zxx}E_\parallel^2+\chi_{zzz}E_z^2 \\
	\end{aligned}
	\label{eq:P-p-in}
\end{equation}
The $\chi_{xxz}$ terms cancel in $P_\perp$, which therefore contains no out-of-plane element.

At $\phi=0$, Eq.~\ref{eq:P-p-in} becomes $P_\parallel=P_x=2\chi_{xxz}E_xE_z$, where the factor of $2$ comes from $\chi_{xzx}=\chi_{xxz}$. 

\subsection{s-input}\label{sec:s-in}
From Table~\ref{table:incidentEFpolarizationcomponents}, substituting $E_x=-E_\perp\sin\phi, E_y=E_\perp\cos\phi, E_z=0$,
\begin{equation}
	\begin{aligned}
		P_x&=-\chi E_\perp^2 \sin{2\phi} \qquad
		P_y&=-\chi E_\perp^2 \cos{2\phi} \qquad
		P_z&=\chi_{zxx}E_\perp^2,
	\end{aligned}
\end{equation}
and after projection,
\begin{equation}
	\begin{aligned}
		P_\parallel&=-\chi E_\perp^2 \sin{3\phi} \qquad
		P_\perp&=-\chi E_\perp^2 \cos{3\phi} \qquad
		P_z&=\chi_{zxx}E_\perp^2.
	\end{aligned}
	\label{eq:P-s-in}
\end{equation}
$P_z\ne0$ although $E_z=0$, because $\chi_{zxx}$ converts the in-plane field into an out-of-plane polarization. An s-polarized fundamental at oblique incidence therefore reaches $\chi_{zxx}$, but not $\chi_{xxz}$ or $\chi_{zzz}$.~\citet{SipePolarization} also give s-in/p-out $\propto \delta_{31} (\chi_{zxx})$, consistent with Sec.~\ref{sec:s-in/p-out}.

\begin{table}[ht]
	\centering
	\caption{Second-order polarization in the frame of the plane of incidence.}
	\begin{tabular}{lccc}
		\toprule
		Input & $P_\parallel$ & $P_\perp$ & $P_z$ \\
		\midrule
		p-in & $\chi E_\parallel^2 \sin{3\phi} + 2\chi_{xxz}E_\parallel E_z$ & $\chi E_\parallel^2 \cos{3\phi}$ & $\chi_{zxx}E_\parallel^2+\chi_{zzz}E_z^2$ \\
		s-in & $-\chi E_\perp^2 \sin{3\phi}$ & $-\chi E_\perp^2 \cos{3\phi}$ & $\chi_{zxx}E_\perp^2$\\
		\bottomrule
	\end{tabular}
	\label{table:inputPolarization}
\end{table}

\subsection{Output: radiated second harmonic}
In reflection the SH beam leaves towards $z>0$, in transmission it crosses the sheet towards $z<0$ along the incident direction. The outgoing direction, s and p unit vectors are,
\begin{equation}
	\begin{aligned}
		\text{Reflection:}\quad\hat{k}&=\sin\theta\hat{e}_\parallel+\cos\theta\hat{z}, \qquad \hat{s}=\hat{e}_\perp, \qquad \hat{p}=\cos\theta\hat{e}_\parallel-\sin\theta\hat{z}, \\
		\text{Transmission:}\quad\hat{k}&=\sin\theta\hat{e}_\parallel-\cos\theta\hat{z}, \qquad \hat{s}=\hat{e}_\perp, \qquad \hat{p}=\cos\theta\hat{e}_\parallel+\sin\theta\hat{z},
	\end{aligned}
\end{equation}
where $\hat{p}$ lies in the plane of incidence with $\hat{p}\cdot\hat{k}=0$. A sheet of polarization radiates a field proportional to the part of $\mathbf{P}$ transverse to $\hat{k}$~\citep{SipePolarization}. An analyzer along $\hat{s}$ or $\hat{p}$ measures,
\begin{equation}
	E_s\propto\mathbf{P}\cdot\hat{s}=P_\perp, \qquad
	E_p\propto\mathbf{P}\cdot\hat{p}=aP_\parallel+bP_z,
\end{equation}
with $a=\cos\theta$ and $b=-\sin\theta$ (reflection) or $b=+\sin\theta$ (transmission). With a substrate, $a$ and $b$ also carry Fresnel and local-field factors and can be complex~\citep{Merano2015}.

\subsection{p-in/s-out and s-in/s-out}\label{sec:s-out}
Since $E_s \propto P_\perp$, Table~\ref{table:inputPolarization} gives
\begin{equation}
	\begin{aligned}
		I_{ps}\propto|\chi|^2 E_\parallel^4 \cos^2{3\phi}, \qquad
		I_{ss}\propto|\chi|^2 E_\perp^4 \cos^2{3\phi},
	\end{aligned}
	\label{eq:Intensity-s-out}
\end{equation}
which are identical in AA and 3R since they contain no out-of-plane component.

Therefore, for pure p or pure s input, the s-polarized second harmonic contains no out-of-plane element. Cross-polarized detection with such input reaches no out-of-plane element in ps and only $\chi_{zxx}$ in sp (Sec.~\ref{sec:s-in/p-out}), and in neither case $\chi_{xxz}$, which~\citet{Patra2026} associate with cross-polarized detection. $\chi_{xxz}$ enters the s-polarized SH only for mixed (s+p) input, through the term $2\delta_{15}f_sE_sE_p$ in Table IV of \citet{SipePolarization}.

\subsection{p-in/p-out}
Since $E_p\propto aP_\parallel+bP_z$, from Table~\ref{table:inputPolarization}
\begin{equation}
	\begin{aligned}
		E_{pp}&\propto a\chi E_\parallel^2 \sin{3\phi} + 2a\chi_{xxz} E_\parallel E_z + b\chi_{zxx} E_\parallel^2 + b\chi_{zzz}E_z^2 \equiv A \sin{3\phi} + B, \\
		A&=a\chi E_\parallel^2, \qquad B=2a\chi_{xxz}E_\parallel E_z + b\chi_{zxx}E_\parallel^2 + b\chi_{zzz}E_z^2,
	\end{aligned}
\end{equation}
and $I_{pp}\propto|A\sin{3\phi}+B|^2$. Since $E_z/E_\parallel=\tan\theta$ and $b/a=\mp\tan\theta$,
\begin{equation}
	r_{pp}=\frac{B}{A}=\tan\theta \frac{2\chi_{xxz} \mp \left( \chi_{zxx} + \chi_{zzz}\tan^2\theta\right)}{\chi} \qquad\left(-: \text{reflection}, +: \text{transmission}  \right)
	\label{eq:r_pp}
\end{equation}

\subsection{s-in/p-out}\label{sec:s-in/p-out}
\begin{equation}
	\begin{aligned}
		E_{sp} &\propto -a\chi E_\perp^2 \sin{3\phi} + b\chi_{zxx}E_\perp^2 \equiv A' \sin{3\phi} + B', \\ 
		A' &= -a \chi E_\perp^2, \qquad B' = b\chi_{zxx}E_\perp^2, \\
		\end{aligned}
\end{equation}
and $I_{sp}\propto|A'\sin{3\phi}+B'|^2$. Since $b/a=\mp\tan\theta$,
\begin{equation}
	r_{sp} =\frac{B'}{A'}=\pm \tan\theta \frac{\chi_{zxx}}{\chi} \\
	\left(+: \text{reflection}, -: \text{transmission}  \right).
	\label{eq:r_sp}
\end{equation}
Eqs.~(\ref{eq:r_pp}) and (\ref{eq:r_sp}) are the free-standing limit of Table IV, (111) face, of~\citet{SipePolarization}.

\begin{table}[ht]
	\centering
	\caption{Azimuthal SH patterns (reflection). $r=0$ in AA by symmetry. The same forms are Eq.~(32) of~\citet{SipePolarization} with $m=3$, where their $\phi$ is measured from an armchair direction.}
	\begin{tabular}{cccc}
		\toprule
		Input/Output & Analyzer detects & Intensity & Out-of-plane elements \\
		\midrule
		ps & $P_\perp$ &  $\propto \cos^2{3\phi}$ & none \\
		ss & $P_\perp$ &  $\propto \cos^2{3\phi}$ & none \\
		pp & $aP_\parallel + bP_z$ &  $|A|^2|\sin{3\phi} + r_{pp}|^2$ & $\chi_{xxz},\chi_{zxx},\chi_{zzz}$ in $r_{pp}$ \\
		sp & $aP_\parallel + bP_z$ &  $|A'|^2|\sin{3\phi} + r_{sp}|^2$ & $\chi_{zxx}$ in $r_{sp}$ \\
		\bottomrule
	\end{tabular}
	\label{table:outputPolarization}
\end{table}

\subsection{Reading the pattern}\label{sec:reading-pattern}
For pp and sp,
\begin{equation}
	\frac{I}{|A|^2} = |\sin{3\phi}+r|^2 = \left( \sin{3\phi} + \mathrm{Re}[r] \right)^2 + \left( \mathrm{Im}[r] \right)^2.
	\label{eq:IbyA}
\end{equation}
The lobes lie at $\sin{3\phi}=\pm1~\left( \phi = 30^\circ, 90^\circ, 150^\circ,...,\text{along armchair} \right)$ for $|\mathrm{Re}[r]|<1$, with heights $|1 \pm r|^2$.

\paragraph{Unequal lobes:} The lobe ratio (large over small lobe, defined for $|\mathrm{Re}[r]|<1$)
\begin{equation}
	L=\frac{\left( 1 + |\mathrm{Re}[r]| \right)^2 + \left( \mathrm{Im}[r] \right)^2}{\left( 1 - |\mathrm{Re}[r]| \right)^2 + \left( \mathrm{Im}[r] \right)^2}
	\label{eq:LobeRatio}
\end{equation}
differs from 1 if and only if $\mathrm{Re}[r]\ne0$.

\paragraph{Zeros:} From Eq.~\ref{eq:IbyA} we find the minima and maxima by setting the differential with respect to $\phi$ to 0.\\
Let,
\begin{equation*}
	\begin{aligned}
		f(\phi)&=\left( \sin{3\phi} + \mathrm{Re}[r] \right)^2 + \left( \mathrm{Im}[r] \right)^2, \\
		f'(\phi)&=6 \left( \sin{3\phi} + \mathrm{Re}[r] \right) \cos{3\phi} = 0, \\
		f''(\phi)&=18\left( \cos{6\phi} - \mathrm{Re}[r]\sin{3\phi} \right).
	\end{aligned}
\end{equation*}
The extrema lie at $\cos{3\phi}=0$ or at $\sin{3\phi}=-\mathrm{Re}[r]$ with $\sin{3\phi}\in[-1,1]$.
\begin{itemize}
	\item At $\cos{3\phi}=0,~\sin{3\phi}=\pm1$, $f''=-18(1\pm\mathrm{Re}[r])$. For $|\mathrm{Re}[r]|<1$, both are maxima ($f''<0$) with heights $\left( 1 \pm \mathrm{Re}[r] \right)^2 + \left( \mathrm{Im}[r] \right)^2$, this gives six lobes with alternate heights along the armchair directions ($\phi=30^\circ,90^\circ,150^\circ,...$). For $|\mathrm{Re}[r]|>1$, the point with $\sin{3\phi}=-\mathrm{sgn}\left( \mathrm{Re}[r] \right)$ becomes a minimum ($f''>0$) of height $\left( 1 - |\mathrm{Re}[r]| \right)^2 + \left( \mathrm{Im}[r] \right)^2$, leaving three lobes.
	\item At $\sin{3\phi}=-\mathrm{Re}[r]\quad \left(|\mathrm{Re}[r]|<1\right)$, $f''=18\left(1-\left(\mathrm{Re}[r]\right)^2\right)>0$. Therefore this point is a minimum with $f=\left(\mathrm{Im}[r]\right)^2$. The zeros only survive if $\mathrm{Im}[r]=0$ and $|\mathrm{Re}[r]|\le1$, and they lie at $\sin{3\phi}=-\mathrm{Re}[r]$, not at the AA zeros $\sin{3\phi}=0$.
\end{itemize}
In short, $\mathrm{Re}[r]$ sets the lobe heights and the position of the minima, and $\mathrm{Im}[r]$ sets their value.

\begin{figure}
	\centering
	\includegraphics[width=0.6\textwidth]{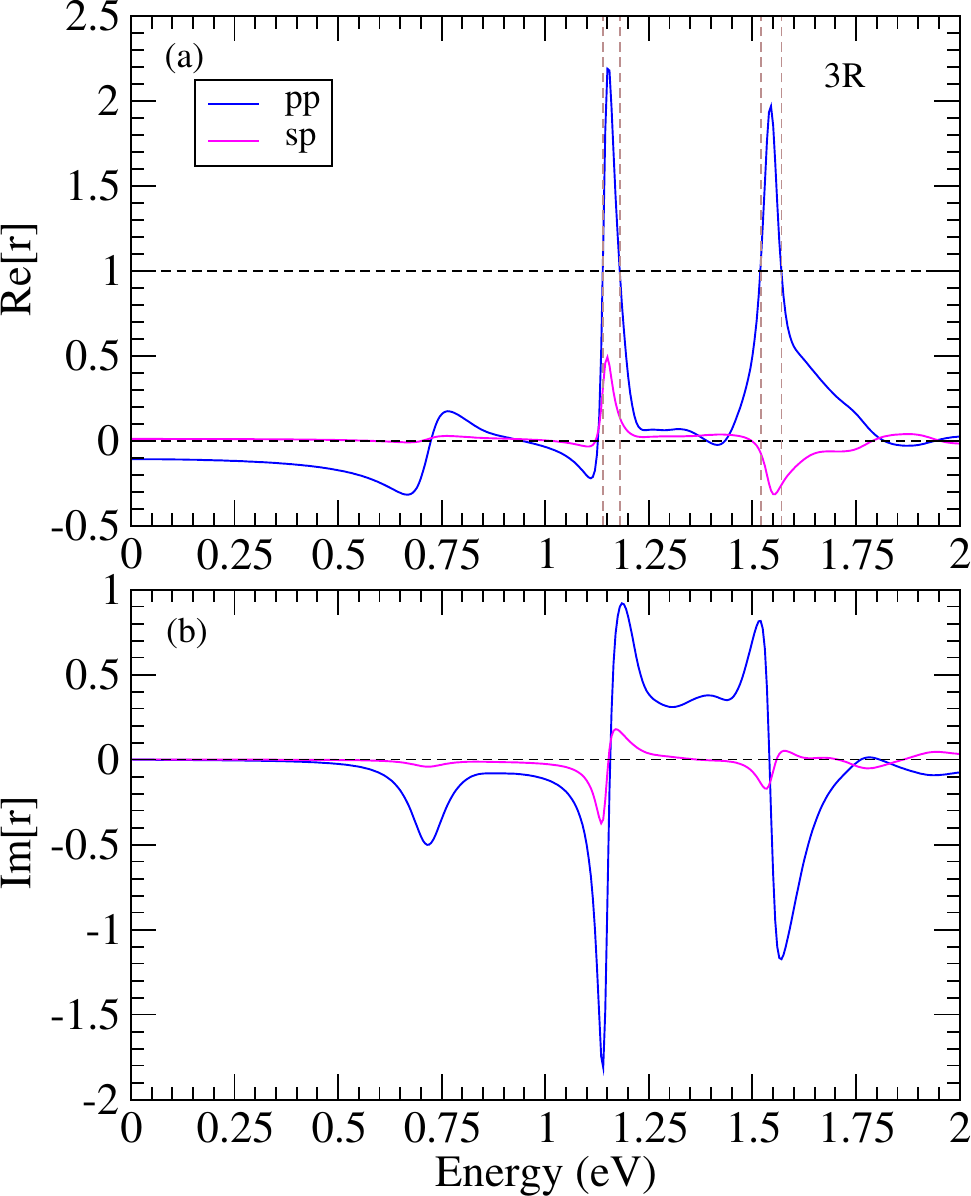}
	\caption{(a) Real and (b) imaginary parts of $r=B/A$ (Eqs.~(\ref{eq:r_pp}) and (\ref{eq:r_sp}), reflection, $\theta=45^\circ$) for the 3R MoS$_2$ bilayer. For pp, $|\mathrm{Re}[r]|>1$ at $1.14$--$1.18$ eV and $1.52$--$1.57$ eV (dashed vertical lines), where the pattern has three lobes. For sp, $|\mathrm{Re}[r]|<1$ over the whole range. In AA, $r=0$ at all energies. Between $2$ and $4$ eV (not shown), $|r|$ stays small.}\label{fig:ratioBbyA}
\end{figure}

\paragraph{At least one signature:} Any $r\ne0$ gives unequal lobes ($\mathrm{Re}[r]\ne0$), lifted zeros ($\mathrm{Im}[r]\ne0$), or both.

\paragraph{Mirror domain:} Under $z\rightarrow-z$ every element with an odd number of $z$ indices changes sign, which gives $r\rightarrow-r$ and swaps the large and small lobes. $L$ and $I_{min}/I_{max}$ are unchanged.

\paragraph{Normal incidence:} $E_z=0$ and $b=0$, and therefore $B=0$ even in 3R.

\begin{figure}
	\centering
	\includegraphics[width=0.65\textwidth]{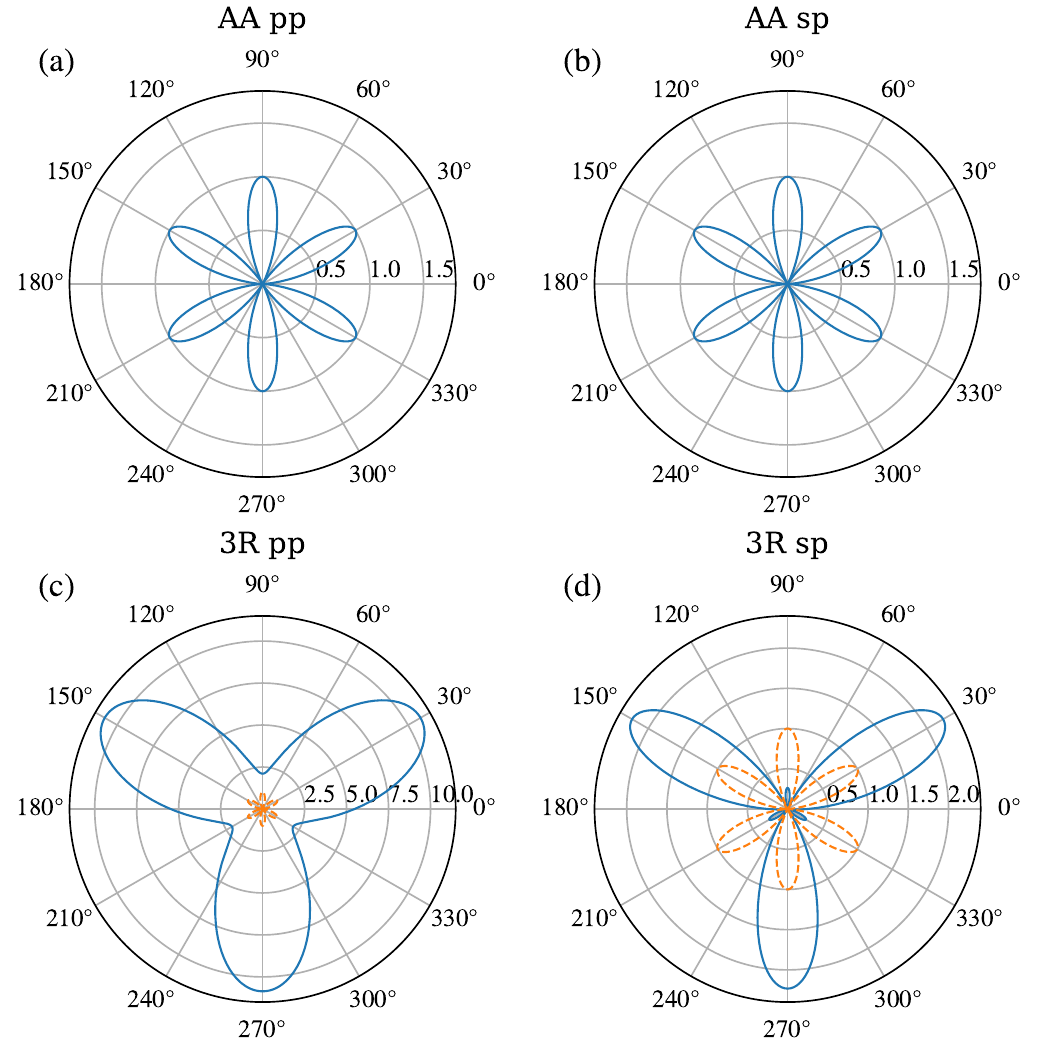}
	\caption{SHG azimuthal patterns at $\hbar\omega=1.150$ eV ($\approx 1078$ nm) and $\theta = 45^\circ$ in reflection for (a, b) AA and (c, d) 3R MoS$_2$ bilayers, for pp (a, c) and sp (b, d). The pp patterns are divided by $|A|^2$ and the sp patterns by $|A'|^2$, the peak of the corresponding $B=0$ pattern (orange dashed lines), which coincides with the AA pattern by symmetry. The pp pattern of 3R has three lobes, since $\mathrm{Re}[r]>1$, and the sp pattern of 3R has a lobe ratio of $8.49$. The radial scales differ between panels.}
	\label{fig:SHG-petals_1.150}
\end{figure}

\begin{figure}
	\centering
	\includegraphics[width=0.7\textwidth]{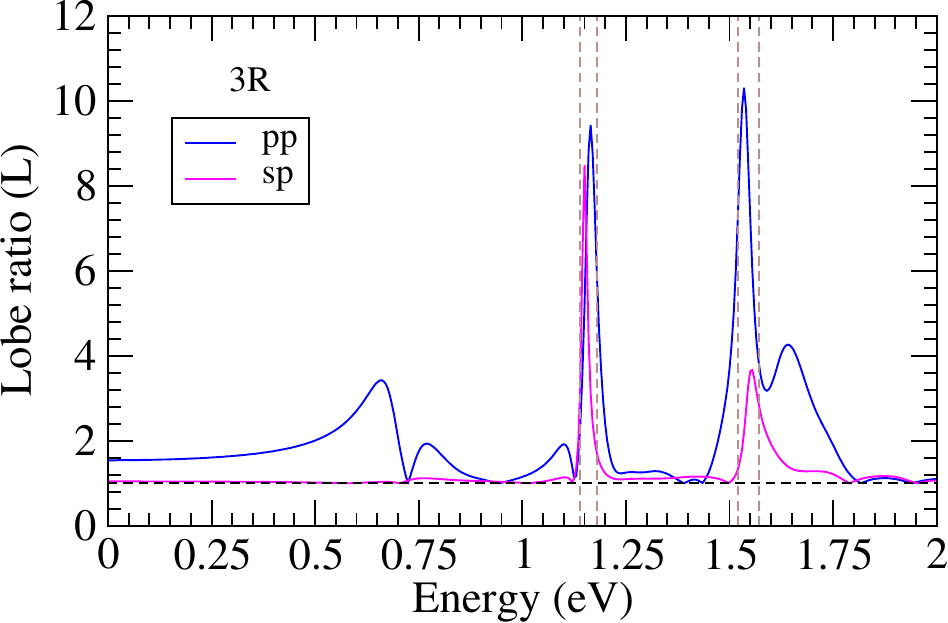}
	\caption{Lobe ratio $L$ (Eq.~\ref{eq:LobeRatio}) of pp and sp patterns of the 3R MoS$_2$ bilayer ($\theta=45^\circ$, reflection). $L$ is undefined inside the three-lobe windows of pp ($1.14$--$1.18$ eV and $1.52$--$1.57$ eV, dashed line). In AA, $L=1$ at all energies. Between $2$ and $4$ eV (not shown), $L$ stays close to 1.}
	\label{fig:LobeRatio}
\end{figure}

\paragraph{SHG patterns at selected energies:}
Figure~\ref{fig:ratioBbyA} shows $r(\omega)$ for 3R, Fig.~\ref{fig:SHG-petals_1.150} the patterns at 1.150 eV, and Fig.~\ref{fig:LobeRatio} the lobe ratio.

At $\hbar\omega=1.475$ eV $\approx 840$ nm (main text, Fig. 4).

\textbf{pp pattern:}
\begin{equation}
	r_{pp}=0.23+i0.48
\end{equation}
This gives three large lobes at $\phi=30^\circ, 150^\circ, 270^\circ$ alternating with three small ones $\phi=90^\circ, 210^\circ, 330^\circ$.
Lobe ratio, $L=2.1$.
Minimum-over-maximum intensity, $\frac{I_{min}}{I_{max}}=0.13$.

\textbf{sp pattern:}
\begin{equation}
	r_{sp}=0.024-i0.029
\end{equation}
Lobe ratio $L=1.10$, $\frac{I_{min}}{I_{max}}=8\times10^{-4}$, almost indistinguishable from the AA pattern at this wavelength. Therefore, pp is the practical probe at $\sim 840$ nm. Since $L$ changes by $\sim 2.9\times$ between $1.45$ eV ($855$ nm) and $1.50$ eV ($827$ nm) (Fig.~\ref{fig:LobeRatio}), the precise ratio is sensitive to effects beyond the independent-particle calculation. However, this sharp change with wavelength is in itself another signature of the 3R stacked bilayer, since AA has a lobe ratio of 1 everywhere.

At $\hbar\omega=1.150$ eV $\approx 1078$ nm (Fig.~\ref{fig:SHG-petals_1.150}),

\textbf{pp pattern:}
\begin{equation}
	r_{pp}=2.19-i0.83
\end{equation}
Since $|\mathrm{Re}[r]|>1$ at this energy (Fig.~\ref{fig:ratioBbyA}), only three lobes exist at $\phi=30^\circ, 150^\circ, 270^\circ$ and the lobe ratio $L$ is undefined. Minimum-over-maximum intensity is $0.194$ and the zeros are lifted.

\textbf{sp pattern:}
\begin{equation}
	r_{sp}=0.49-i0.07
\end{equation}
The lobe ratio $L=8.49$ with $\frac{I_{min}}{I_{max}}=0.002$. Around this energy, $L$ changes by $\sim 6.2\times$ between $1.13$ eV ($\sim 1097$ nm) and $1.15$ eV ($\sim 1078$ nm), i.e., from $L=1.37$ ($1.13$ eV) to $8.49$ ($1.15$ eV), then drops back to almost equal lobes at $\sim 1.2$ eV ($\sim 1033$ nm). Hence, at $\sim 1.150$ eV, the fingerprints for 3R MoS$_2$ bilayers are strong in both pp (three lobes) and sp (alternate lobes with large lobe ratio).

\subsection{Dependence on wavelength}\label{sec:wavelength_dependence}
In a 3R bilayer, both the $\phi$-independent and the threefold terms are electric-dipole responses of the sheet itself. Their ratio $r$ is a material property that can be computed from the electronic structure. Below the two-photon absorption edge (half of the direct gap), the susceptibilities are purely dispersive~\citep{Wang&Guo}, and $r$ is real (low-energy end of Fig.~\ref{fig:ratioBbyA}). The 3R pattern then keeps zeros, displaced to $\sin{3\phi}=-\mathrm{Re}[r]$, and has unequal lobes with $L\approx1.5$ for pp (Fig.~\ref{fig:LobeRatio}). Near resonances $r$ is complex and changes quickly with photon energy, as anticipated for symmetry-resolved SHG in general~\citep{GuoRohAhn2026}. Since $r\propto1/\chi_{xxy}^{(2)}$, the contrast is largest when the in-plane response is weak. For pp, $|\mathrm{Re}[r]|$ exceeds 1 at $1.14$--$1.18$ eV and $1.52$--$1.57$ eV (Fig.~\ref{fig:ratioBbyA}). Because these windows arise from minima of $|\chi_{xxy}^{(2)}|$, their exact positions are sensitive to effects beyond the independent-particle calculation. The same 3R bilayer can therefore show unequal lobes, lifted zeros with nearly equal lobes, or only three lobes, depending on the wavelength, while AA keeps six equal lobes with zeros at every wavelength. A wavelength scan is therefore a stronger test than a single wavelength to distinguish between the two stackings. The Ti:sapphire laser of the SHG microscope in~\citet{Yang2026} ($680$--$1080$ nm, $1.15$--$1.82$ eV) reaches both three-lobe windows of 3R.

\section{Photocurrents at oblique incidence}
The same algebra applies to the shift current since it has the same tensor form, and for linear polarization $J_a = \sigma^{abc}E_bE_c^*$ with real $\sigma^{abc}$ symmetric in $b,c$~\citep{AhnGuoNagaosa}. No radiation step is involved, since contacts measure each current component directly. Replacing $\chi\rightarrow\sigma$ and $\mathbf{P}\rightarrow\mathbf{J}$ in Table~\ref{table:inputPolarization}, with $E_\parallel=E\cos{\theta}$, $E_z=E\sin{\theta}$ (p input) and $E_\perp=E$ (s input) gives
\begin{equation}
	\begin{aligned}
		J_\parallel &= E^2 \left( \sigma^{xxy} \cos^2{\theta} \sin{3\phi} + 2\sigma^{xxz} \sin\theta \cos\theta \right), \\
		J_\perp &= E^2 \sigma^{xxy} \cos^2{\theta} \cos{3\phi}, \\
		J_z &= E^2 \left( \sigma^{zxx} \cos^2\theta + \sigma^{zzz} \sin^2\theta \right), \\
	\end{aligned}
	\label{eq:sc-p-polarized}
\end{equation}
for p-polarized excitation, and
\begin{equation}
	\begin{aligned}
		J_\parallel &= -E^2 \sigma^{xxy} \sin{3\phi}, \\
		J_\perp &= -E^2 \sigma^{xxy} \cos{3\phi}, \\
		J_z &= E^2 \sigma^{zxx},
	\end{aligned}
	\label{eq:sc-s-polarized}
\end{equation}
for s-polarized excitation.

With p input at oblique incidence, the in-plane current along the plane of incidence in 3R contains the $\phi$-independent part $2\sigma^{xxz}\sin\theta\cos\theta E^2 = \sigma^{xxz}E^2\sin{2\theta}$, which vanishes in AA. When the plane of incidence lies along zigzag ($\phi=0$), this part is the whole of $J_\parallel$. For $\theta=0^\circ$, the vertical photocurrent is $J_z=\sigma^{zxx}E^2$ for both p-polarized input and s-polarized input. Hence, $J_z$ is polarization independent at normal incidence in 3R. At oblique incidence, $J_z(p)/J_z(s)=\cos^2{\theta} + (\sigma^{zzz}/\sigma^{zxx})\sin^2{\theta}$, and a measurement of this ratio at a known $\theta$ gives $\sigma^{zzz}/\sigma^{zxx}$.

\section{Monolayer spectra}
\begin{figure}[!ht]
	\centering
	\includegraphics[width=0.55\textwidth]{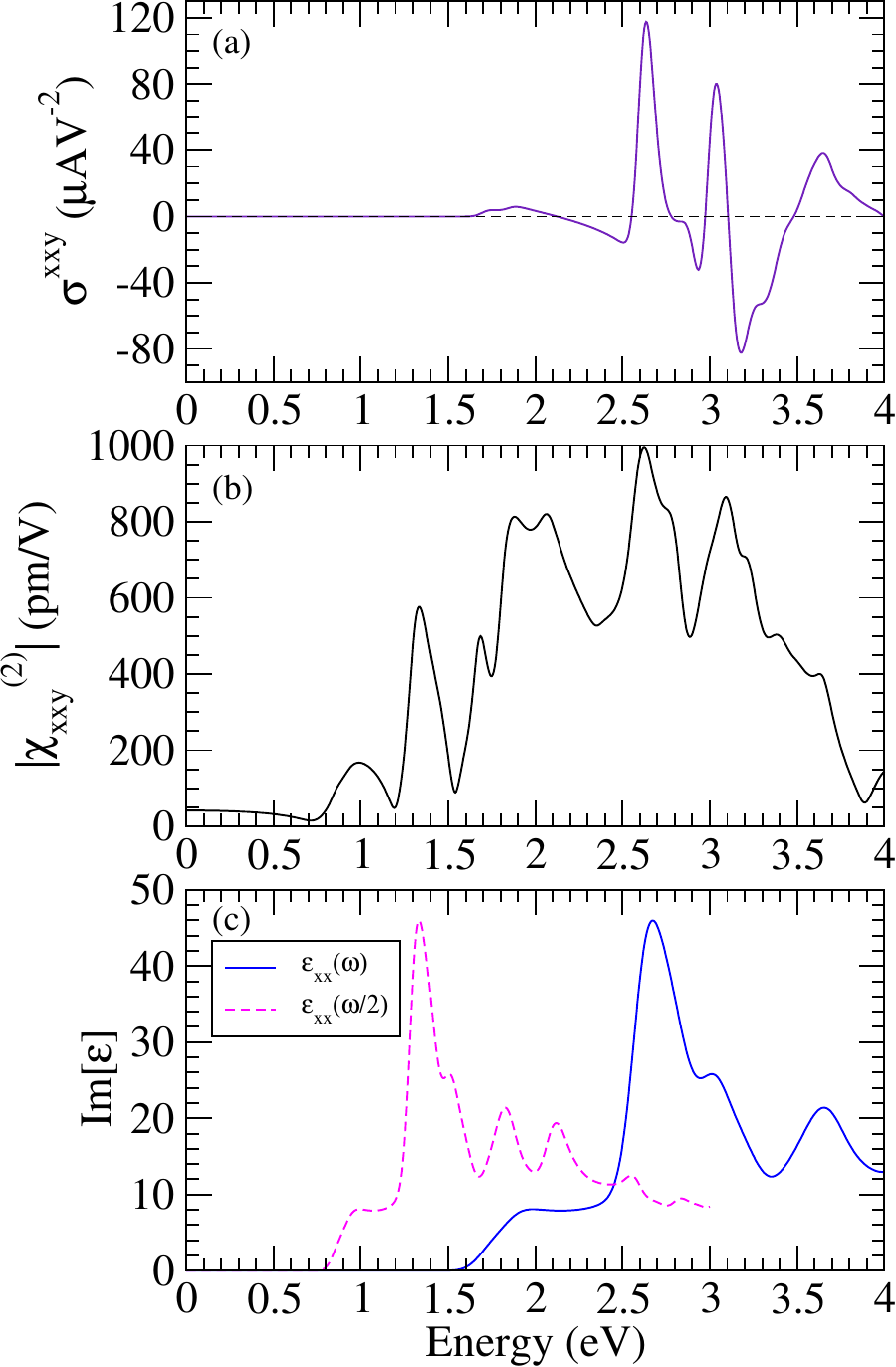}
	\caption{Linear and second-order responses of the MoS$_2$ monolayer, normalized by $h$: (a) $\sigma^{xxy}$, (b) $|\chi_{xxy}^{(2)}|$, (c) $\mathrm{Im}[\varepsilon_{xx}]$ plotted against $\hbar\omega$ and $\hbar\omega/2$.}
	\label{fig:Monolayer-spectra}
\end{figure}
\bibliographystyle{unsrtnat}
\bibliography{MoS2-refs}